\documentclass[twocolumn,astrosym,apj]{aastex631}
\usepackage{graphicx,amssymb,amsmath}    
\usepackage{amsthm,amsfonts,amscd,wasysym,cleveref}

\shorttitle{BEES: Ionized gas properties of proximity-zone-selected $z\sim6$ quasars}
\shortauthors{Ishikawa et al.}

\graphicspath{{./}{}}
\newcommand{\progNum}{3079}
\newcommand{\progGTO}{1218}

\newcommand{\targA}{J1335$+$3533}
\newcommand{\targB}{J158$-$14}
\newcommand{\targC}{J2100$-$1715}
\newcommand{\targD}{J2229$+$1457}
\newcommand{\targE}{J0100$+$2802}

\newcommand{\qdfit}{\texttt{q3dfit}}

\newcommand{\qdfiturl}{\url{https://q3dfit.readthedocs.io/en/latest/index.html}}
\newcommand{\snowBlindurl}{\url{https://github.com/mpi-astronomy/snowblind}}
\newcommand{\nsclean}{\url{https://github.com/JWST-Templates/NSClean}}

\newcommand{\OI}{[\textrm{O}~\textsc{i}]}

\newcommand{\OIII}{[\textrm{O}~\textsc{iii}]}

\newcommand{\NII}{[\textrm{N}~\textsc{ii}]}

\newcommand{\SII}{[\textrm{S}~\textsc{ii}]}

\newcommand{\Lya}{${\rm Ly\alpha}$}
\newcommand{\Ha}{${\rm H\alpha}$}
\newcommand{\Hb}{${\rm H\beta}$}

\newcommand{\CII}{[\textrm{C}~\textsc{ii}]}
\newcommand{\CIIlambda}{[\textrm{C}~\textsc{II}]$\lambda158\mu$m}

\newcommand{\Mbh}{${M}_{BH}$}

\newcommand{\Mstar}{${M}_{*}$}

\newcommand{\BHstar}{${M}_{BH}$-${M}_{*}$}

\newcommand{\NIIHa}{[\textrm{N}~\textsc{ii}]/{$\rm H\alpha$}}
\newcommand{\SIIHa}{[\textrm{S}~\textsc{ii}]/{$\rm H\alpha$}}
\newcommand{\OIHa}{[\textrm{O}~\textsc{i}]/{$\rm H\alpha$}}
\newcommand{\OIIIHb}{[\textrm{O}~\textsc{iii}]/{$\rm H\beta$}}
\newcommand{\HaHb}{${\rm H\alpha}/{\rm H\beta}$}

\newcommand{\mum}{$\mu$m}

\begin{document}

\title{BEES: Ionization and gas dynamics around $z\sim6$ quasars with the JWST NIRSpec Integral Field Unit}

\newcommand{\MKI}{MIT Kavli Institute for Astrophysics and Space Research, Massachusetts Institute of Technology, Cambridge, MA 02139, USA}
\newcommand{\MIT}{Department of Physics, Massachusetts Institute of Technology, Cambridge, MA 02139, USA}


\correspondingauthor{Yuzo Ishikawa}
\email{yishika2@mit.edu}

\author[0000-0001-7572-5231]{Yuzo Ishikawa}
\affiliation{\rm \MKI}

\author[0000-0003-2895-6218]{Anna-Christina Eilers}
\affiliation{\rm \MIT}
\affiliation{\rm \MKI}

\author[0000-0001-8986-5235]{Dominika {\v{D}}urov{\v{c}}{\'\i}kov{\'a}}
\affiliation{\rm \MIT}
\affiliation{\rm \MKI}

\author[0000-0002-5367-8021]{Minghao Yue}
\affiliation{\rm Steward Observatory, University of Arizona, 933 North Cherry Avenue, Tucson AZ 85718, USA}

\author[0000-0002-4770-6137]{Fabrizio Arrigoni Battaia}
\affiliation{\rm Max Planck Institut f\"ur Astrophysik, Karl-Schwarzschild-Str. 1, 85748 Garching, Germany}

\author[0000-0002-4554-4488]{Rebekka Bieri}
\affiliation{\rm Department of Astrophysics, University of Zurich, 8057 Zurich, Switzerland}

\author[0000-0002-2183-1087]{Laura Blecha}
\affiliation{\rm Department of Physics, University of Florida, Gainesville, FL 32611, USA}


\begin{abstract}
Observations of high-redshift quasars hosting $10^9M_{\astrosun}$ supermassive black holes (SMBHs) within the first Gyr of cosmic history challenge our understanding of early SMBH and galaxy growth. Using JWST/NIRSpec IFU, we have obtained spatially resolved spectroscopy of five quasars at $z\sim6$ that were selected based on their small proximity zone sizes observed in their rest-UV spectra, indicating short quasar lifetimes and thus recent triggering of their quasar activity. In $\rm\sim19~hour$ observations, we find that the nebular emission - i.e.~\Ha, \OIII, \Hb, \NII, \SII, and \OI\ - and gas dynamics vary widely among the targets. Both kinematic and line ratio ionization analyses indicate that the diffuse nebulae mostly trace star-forming gas. The stellar masses inferred from gas-phase metallicities appear to be broadly consistent with the local \BHstar\ scaling relation. We do not find any signs of quasar-driven outflows. One quasar, \targB, shows signs of ordered rotation; this system was found to be much older than the rest of the sample, which are dispersion-dominated. These $z\sim6$ quasars appear to reside in star-forming host environments, possibly enabled by the short quasar lifetime and lack of early feedback. These results suggest that the earliest SMBHs can coexist with star-forming host galaxies.
\end{abstract}


\section{Introduction} \label{sec-intro}
Perhaps two of the biggest questions in modern astrophysics are: how do SMBHs form and grow, and how do they co-evolve together with their host galaxies. The existence of these SMBHs with masses reaching $\sim10^9\ M_{\astrosun}$, within the first billion years after the Big Bang, poses serious questions to the first seeds and growth history, which remain unclear \citep[e.g.][]{FanX2006b, Volonteri2010, Mortlock2011, Volonteri2016, Banados2018a}.

In the local universe, co-evolution of the SMBH and host galaxy is implied from empirical correlations between the properties of the SMBHs and their host galaxies \citep[e.g.][]{KormendyHo2013}. Whether these correlations persist in the early universe, however, remains an open question. Recent studies suggest the prevalence of overmassive SMBHs with respect to their host galaxy masses at $z\gtrsim6$ \citep[e.g.][]{Pacucci2023, Ubler2023, Maiolino2024, YueM2024b}, while others argue against this trend \citep[][]{Stone2024, LiJ2025}. These contrasting results highlight uncertainties in the physical mechanisms shaping the SMBH-galaxy relation, including black hole seeding and accretion \citep[e.g.][]{Inayoshi2020, Pacucci2024}, as well as the rapid growth and star formation of early galaxies \citep[e.g.][]{Habouzit2022,Harikane2023a,Finkelstein2024}. 

Although the details of early SMBH growth are uncertain, SMBH-galaxy co-evolution likely results from the interplay between fueling and feedback. Early quasar environments are believed to be dynamic with gas-rich galaxy mergers \citep{Venemans2017, Marshall2025} that may trigger starburst and quasar activity. Likewise, quasar feedback, manifested as large-scale outflows and heating of the interstellar gas, is believed to regulate the growth of SMBHs and their host galaxies \citep{Fabian2012, KingPounds2015} and produce bright, extended ionized halos at $\sim10\textrm{ kpc}$-scales \citep{Costa2022}. Recent work suggests that quasar feedback may be prevalent at $z\gtrsim5$ \citep{LiuW2026}. Thus, studying the ionized gas phase that traces the complex interactions of the quasar radiation and the surrounding environment is key to understanding quasar feedback. The ionized gas traces the interaction between quasars and their surroundings through its kinematics (e.g.~outflows, inflows, turbulence, rotation), star formation properties and ionization conditions (including temperature, density, metallicity, and ionization states). However, the physical conditions of the gas interplay at $z\gtrsim6$ remained largely unknown until the advent of the James Webb Space Telescope (JWST) and its unprecedented sensitivity and spatial resolution in the near- and mid-infrared, especially the NIRSpec integral field unit (IFU) spectroscopy at $z\gtrsim6$ \citep[e.g.][]{Marshall2023,Decarli2024,Marshall2024,Marshall2025}. 

To investigate early feedback and assembly processes, we focus on a sample of quasars at $z\sim6$, including quasars with small \Lya\ proximity zones ($R_p\lesssim\rm 2~pMpc$), which are indicative of recent triggering. The proximity zone traces a region around the quasar where the ultraviolet (UV) photons ionize the surrounding intergalactic medium and enhance transparency to \Lya\ photons \citep[e.g.][]{FanX2006b,Eilers2017,Eilers2020}. Recent work on these quasars ($t_Q\lesssim10^6\rm yr$) points to a correlation between the quasar lifetimes inferred from the proximity zone sizes and the spatial extent of the ionized \Lya\ nebula, as measured independently of the line-of-sight (LOS) proximity-zone analysis \citep{Durovcikova2025a}. We note that, in rare cases, the \Lya\ proximity zones of otherwise ``older'' quasars may be truncated by foreground absorption, as is the case with PSO J158-14 \citep{Durovcikova2025b}. Short proximity zone measurements and the inferred quasar lifetimes may be due to episodic SMBH growth, triggered by dynamical events such as mergers or gravitational instabilities and regulated by quasar feedback \citep[e.g.][]{Eilers2017, Davies2019, Inayoshi2020,LiJ2025}. These assembly and feedback processes are expected to leave signatures in the surrounding gas; however, the kinematics, ionization conditions, and star-forming properties of the ionized gas surrounding these early quasars remain poorly constrained.

In this paper, we explore the host galaxy properties of young quasars with short lifetimes. This work is part of the GO Cycle 2 program \#\progNum\ (PI: Eilers) - Black hole Extended Emission Search (BEES) that observed four quasars at $z\sim6$ with small \Lya\ proximity zones using the JWST \citep{Gardner2006} Near-Infrared Spectrograph (NIRSpec; \citealt{Jakobsen2022}) instrument in the integral field unit (IFU; \citealt{Boker2022}) mode.  We also supplement our analysis with an additional quasar, observed through the GTO program \#\progGTO\ (PI: Luetzgendorf), for a total of five quasars. The primary goals of this BEES paper are to detect and characterize the diffuse ionized gas surrounding these $z\sim6$ quasars. Another goal of BEES, addressed by \citet{Durovcikova2025c}, is also to find the connection between the extent of the ionized nebula and quasar lifetime inferred from the proximity zone measurements. 

\begin{table*}
\centering
\caption{Summary of observations with JWST/NIRSpec IFU. The quasar redshifts, $z$, were derived with ALMA observations of \CII$\lambda158$\micron\ \citep{Eilers2020}. The proximity zone sizes, $R_p$, were derived from \cite{Eilers2018b}, \cite{Eilers2021} and \cite{Davies2020}. For \targB\, we quote the published $R_p$ value \citep{Eilers2020}; however, recent observations indicate that it is likely truncated by a foreground \Lya\ absorber \citep{Durovcikova2025b}, thus implying a longer lifetime. Throughout this paper, \targB\ is therefore treated as an ``old'' quasar despite its nominally small $R_p$. The four targets from GO-\progNum\ were observed with 8-point dithers, while \targE\ from GTO-\progGTO\ was observed with 6-point dithers. The typical SMBH single-epoch mass of each quasar is $M_{BH}\sim10^9~M_{\astrosun}$ \citep{Durovcikova2025c}.} 
\label{tab:obsv} 
\begin{tabular}{lccccccc}
    \hline
    Target  & RA & DEC & z & $R_p$ & JWST & NIRSpec mode  & Exp. time\\
    -  & (J2000) & (J2000) & - & (pMpc) & - & - &(seconds)\\
    \hline
    SDSS J0100$+$2802  & 01:00:13.020 & $+$28:02:25.80 & 6.3270 & $7.12\pm0.13$ & GTO-\progGTO\ & G395H/F290LP& 21883.332\\
    PSO J158$-$14      & 10:34:46.516 & $-$14:25:16.87 & 6.0685 & $1.95\pm0.14$\textbf{*} & GO-\progNum\ & G395M/F290LP & 11671.112\\
    SDSS J1335$+$3533  & 13:35:50.809 & $+$35:33:15.80 & 5.9012 & $0.78\pm0.15$ & GO-\progNum\ & G395M/F290LP & 11671.112\\
    CFHQS J2100$-$1715 & 21:00:54.698 & $-$17:15:22.00 & 6.0806 & $0.37\pm0.15$ & GO-\progNum\ & G395M/F290LP & 11671.112\\
    CFHQS J2229$+$1457 & 22:29:01.650 & $+$14:57:09.00 & 6.1517 & $0.47\pm0.15$ & GO-\progNum\ & G395M/F290LP & 11671.112\\
    \hline
\end{tabular}
\end{table*}

In Section \ref{sec-dataRedux} we outline the JWST observations and data reduction. In Section \ref{sec-specAnaly}, we present the spectral analyses. We discuss the results in Section \ref{sec-results} and the interpretation in Section \ref{sec-discuss}. And, finally, conclude in Section \ref{sec-concl}. All spectral fits are performed with wavelengths in the vacuum scale. We adopt the $\Lambda$CDM cosmology with $h = 0.7$, $\Omega_M = 0.3$, and $\Omega_{\Lambda} = 0.7$.

\section{Observations and data reduction }\label{sec-dataRedux}
Here we briefly outline observation setup and data reduction. NIRSpec IFU observations were set up with G395M/F290LP and G395H/F290LP modes, providing a wavelength coverage of 2.87 \mum\ to 5.1 \mum. The wavelength-dependent spectral resolution ranges for G395M/F290LP and G395H/F290LP are $600-1400$ and $1000-4000$, respectively. There were no dedicated target verification and MSA leakage correction exposures. We used small cyclic dither patterns (8- or 6-point) to improve the spatial sampling of the point-spread-function (PSF), and used the NRSIRS2RAPID and NRSIRS2 readout modes, respectively. We summarize the targets observed in Table \ref{tab:obsv}, including the exposure times.

We reduce the NIRSpec data following the methods outlined by \cite{Vayner2023} and \cite{Ishikawa2025a}. Data reduction was completed using the STScI JWST pipeline (version 1.17.1; \citealt{jwst1-17-1}) with Calibration References Data System (version 12.0.9) and \texttt{jwst\_1299.pmap}. We run the standard data reductions for each dither exposure, described here, before combining into a single datacube. The first stage, \texttt{Detector1Pipeline}, performs standard infrared detector reductions, including dark subtraction, data quality flagging, and bias subtraction on uncalibrated files to produce rate files. We correct for the $1/f$ noise \citep{Schlawin2020} using \texttt{nsclean}\footnote{\nsclean} \citep{Rauscher2024}. We also use \texttt{snowblind}\footnote{\snowBlindurl} to correct for snowball effects and cosmic rays. Then, these rate files are processed by \texttt{Spec2Pipeline}, which assigns the world coordinate system to each frame, applies flat-field corrections, flux calibrates, and extracts the 2D spectra to build 3D datacubes for each dither exposure. Finally, we use the Photutils \texttt{reproject} \citep{photutils2024} routine, which aligns the dither exposures and combines them into a single datacube at the desired spatial resolution. We construct two sets of datacubes with a spatial resolution of $50\rm~mas$ per pixel and $100\rm~mas$ per pixel. The lower resolution $100\rm~mas$ cube provides higher signal-to-noise per spatial element. On the other hand, the $50\rm~mas$ cube offers higher spatial resolution at a cost of a lower signal per resolution element. The final combined dithering pattern allows for a slightly larger field-of-view (FOV) of roughly $4\arcsec \times 4\arcsec$. We identify and mask regions affected by the MSA leakage in the final datacubes; their potential impact on the recovered ionized emission is considered in the subsequent analysis. Since no dedicated background exposures were taken, we extract the wavelength-dependent background spectrum from the combined datacube. At each wavelength channel, we measure the mean background flux, avoiding the bright PSF structures. Then we fit a smooth polynomial to generate a master background spectrum, which we subtract from the entire datacube to produce the final background-subtracted datacube. We quantify the sensitivity of the data, using the root-mean-square (RMS) noise measured in the source-free regions of the final background-subtracted datacube, to be $10^{-22}~\textrm{erg}~\textrm{s}^{-1}~\textrm{cm}^{-2}~\textrm{\AA}$.

\section{Spectral Analysis}\label{sec-specAnaly}
\subsection{Quasar subtraction and spectral fit}\label{sec-specAnaly-q3d}
A major challenge to studying the faint emission around a quasar is that the quasar typically outshines its host galaxy by tens or hundreds of times. Extracting the faint extended host emission involves carefully modeling the unresolved quasar PSF emission. The BEES project explores two complementary approaches to separate the quasar and host emission, reflecting different science goals. One method is to model the quasar PSF based on the broad emission line wings \citep[e.g.][]{Decarli2024, Durovcikova2025c}, which provides an efficient way to detect the extended emission. In this paper, we use \qdfit\footnote{\qdfiturl} \citep{q3dfit2023} to simultaneously model the unresolved quasar and the faint extended emission across the full spectral range, enabling robust spaxel-by-spaxel measurements of the emission line fluxes and kinematics \citep[e.g.][]{Vayner2023,LiuW2024,Ishikawa2025a}.

\begin{figure*}
    \begin{center} 
    \includegraphics[width=0.98\textwidth]{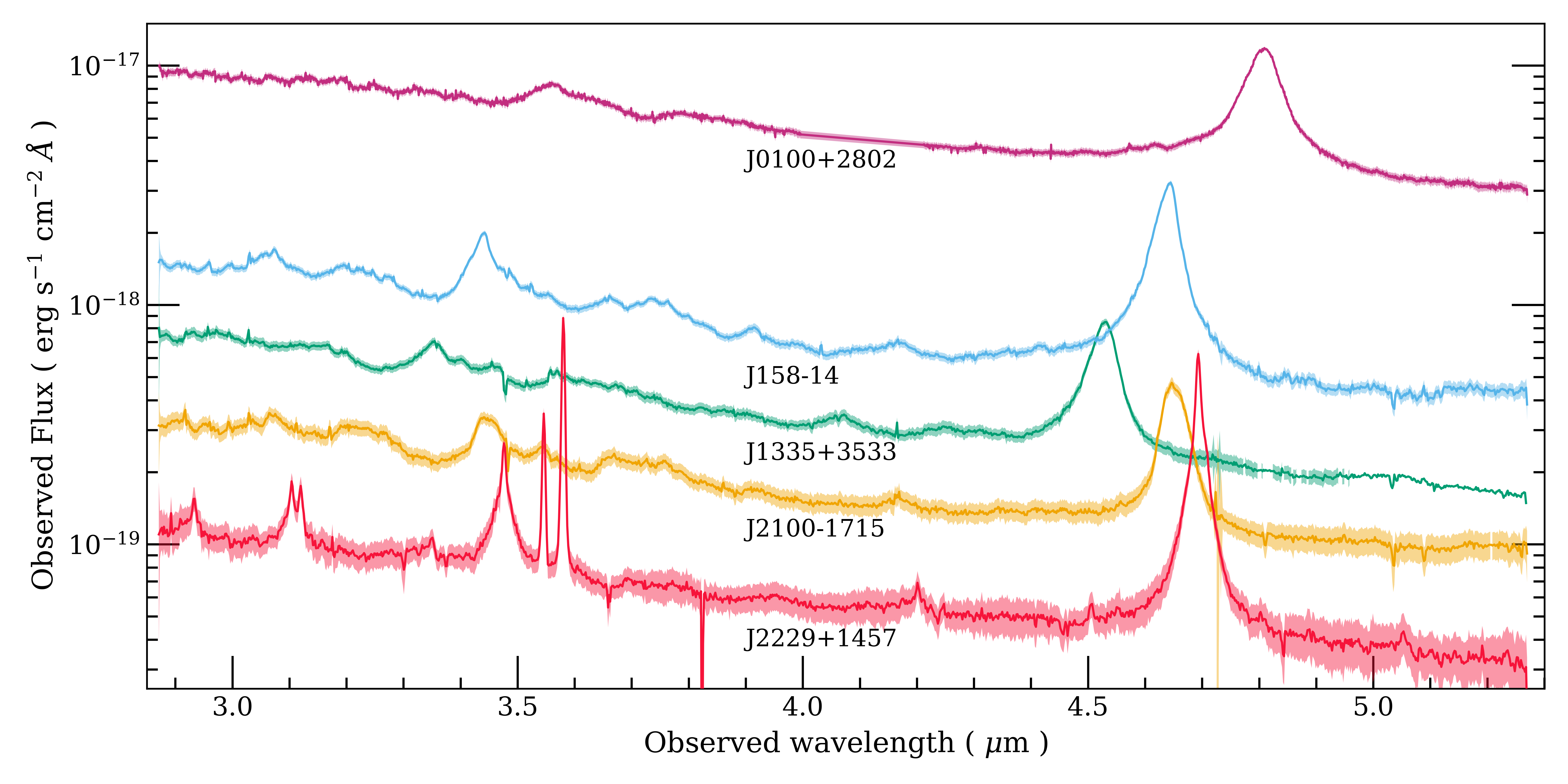}
     \end{center}
     \vspace{-0.5cm}
    \caption{We compare the observed NIRSpec spectra of the five quasars extracted from circular apertures with radius $0.1''$ to set the quasar template for \qdfit. We also show the $1\sigma$ errors for each spectrum. Of the sample, \targD\ shows the prominent narrow line emission features. The gap around $4.1~\rm{\mu}m$ in the \targE\ spectra corresponds to the detector gap between NRS1 and NRS2. Although both the high-resolution G395H and medium-resolution G395M observations are equally deep, the G395H data (\targE) exhibit higher noise per pixel, primarily due to the finer spectral sampling which reduces the SNR per channel relative to the lower resolution data (\targA, \targB, \targC, and \targD).}
    \label{fig:aperspect}
\end{figure*}

\qdfit\ performs maximal-contrast subtraction of the quasar spectral PSF by using the spectral differences between the quasars and their host galaxies. \qdfit\ simultaneously fits the quasar continuum emission ($I^s_{\textrm{QSO}}$), based on an empirically determined quasar spectral template, the ``host'' continuum emission model ($I^s_{\textrm{host}}$), which consists of a second-order polynomial continuum, and emission lines ($I^{s,i}_{\textrm{line}}$) such as \Ha\ across the NIRSpec datacube \citep{Vayner2023}. The effective \qdfit\ spectral model ($I^s_{\textrm{Q3D}}$) that is fit at each spaxel can be expressed as \citep{Rupke2017,LiuW2024}:
\begin{equation}
    I^s_{\textrm{Q3D}} = I^s_{\textrm{QSO}}+I^s_{\textrm{host}}+\Sigma_i I^{s,i}_{\textrm{line}}.
\end{equation}

The quasar template is created by extracting a circular aperture spectrum centered on the quasar with radius of $r=0.1\arcsec$. We show the corresponding quasar spectra in Figure \ref{fig:aperspect}. At each spaxel, the quasar template is then scaled to find the best fit $I^s_{\textrm{QSO}}$. No assumptions are made about the shape of the quasar PSF or the polynomial continuum emission. To account for the infrared wavelength-dependent PSF of JWST, \qdfit\ applies a wavelength-dependent correction factor, which is sufficient when fitting emission lines \citep{q3dfit2023}. Previous work \citep{Vayner2024,LiuW2024} and our work using \qdfit\ show that the spatial distribution of the reconstructed quasar emission with \qdfit\ matches the NIRSpec PSF \citep{Bentz2025}. This means that \qdfit\ successfully models and subtracts the empirically-determined quasar PSF emission.

\begin{figure*}
    \begin{center} 
    \begin{tabular}{c}
    \includegraphics[width=\textwidth]{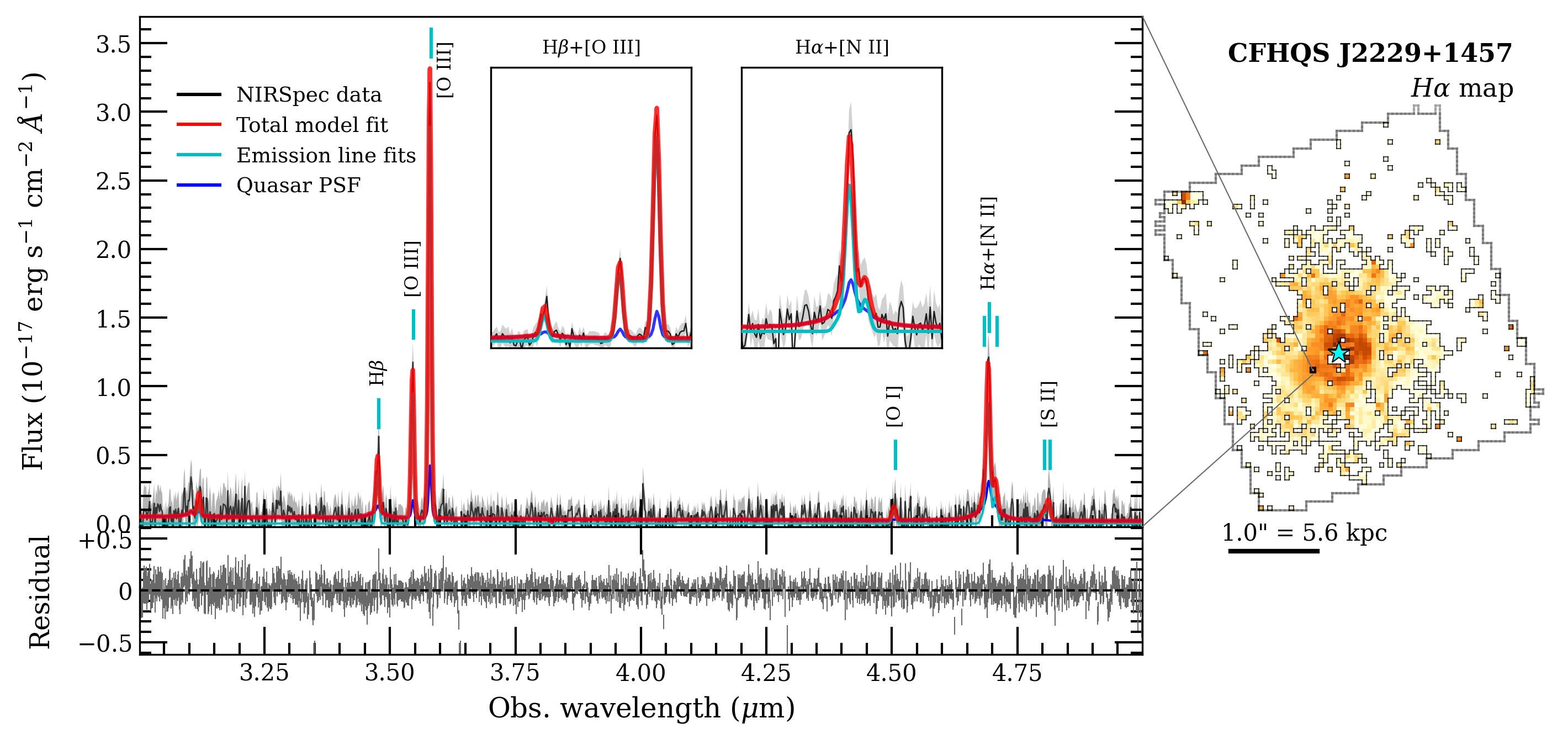} \\
    \includegraphics[width=\textwidth]{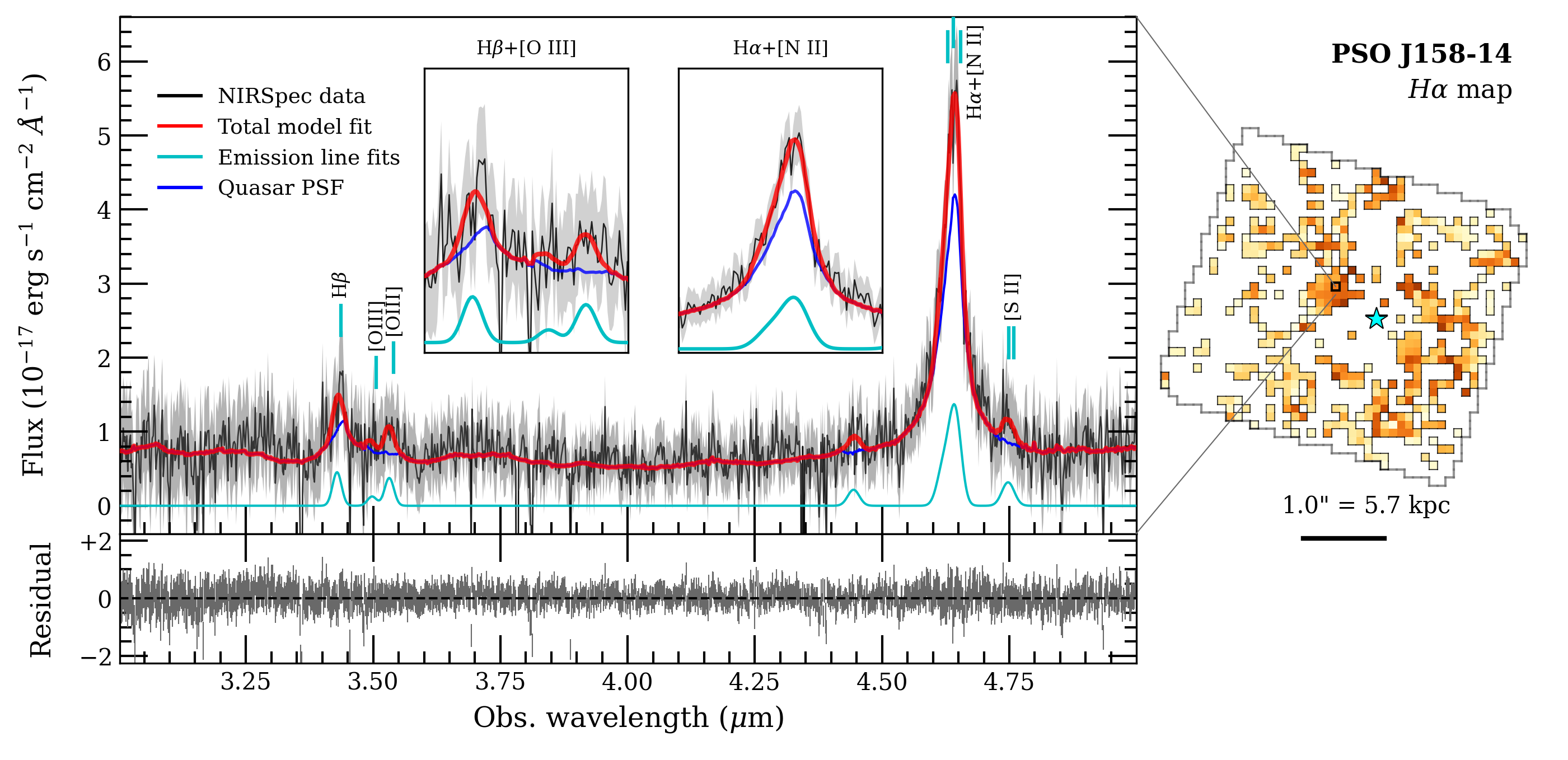}\\
    \end{tabular}
     \end{center}
     \vspace{-0.5 cm}
    \caption{We show sample spectral fits from select spaxels for \targD\ (top) and \targB\ (bottom). The top panel in each spectrum compares the data and models. The bottom panel shows the $(\rm data - model)$ residuals. The observed spectra are shown as black solid lines, and the best fit \qdfit\ model in red solid line. The continuum (quasar PSF + host) components are shown as blue solid lines, and the emission line components (\Ha, \Hb, \OIII, \NII, \SII, \OI\ if detected) are shown as solid teal lines and are labeled where appropriate. The polynomial host continuum is too faint to be considered in the final fit. We indicate the selected spaxel in the \Ha\ map insert (right panel).}
    \label{fig:q3dspect}
\end{figure*}

\begin{figure*}
    \begin{center} 
    \begin{tabular}{c}
    \includegraphics[width=\textwidth]{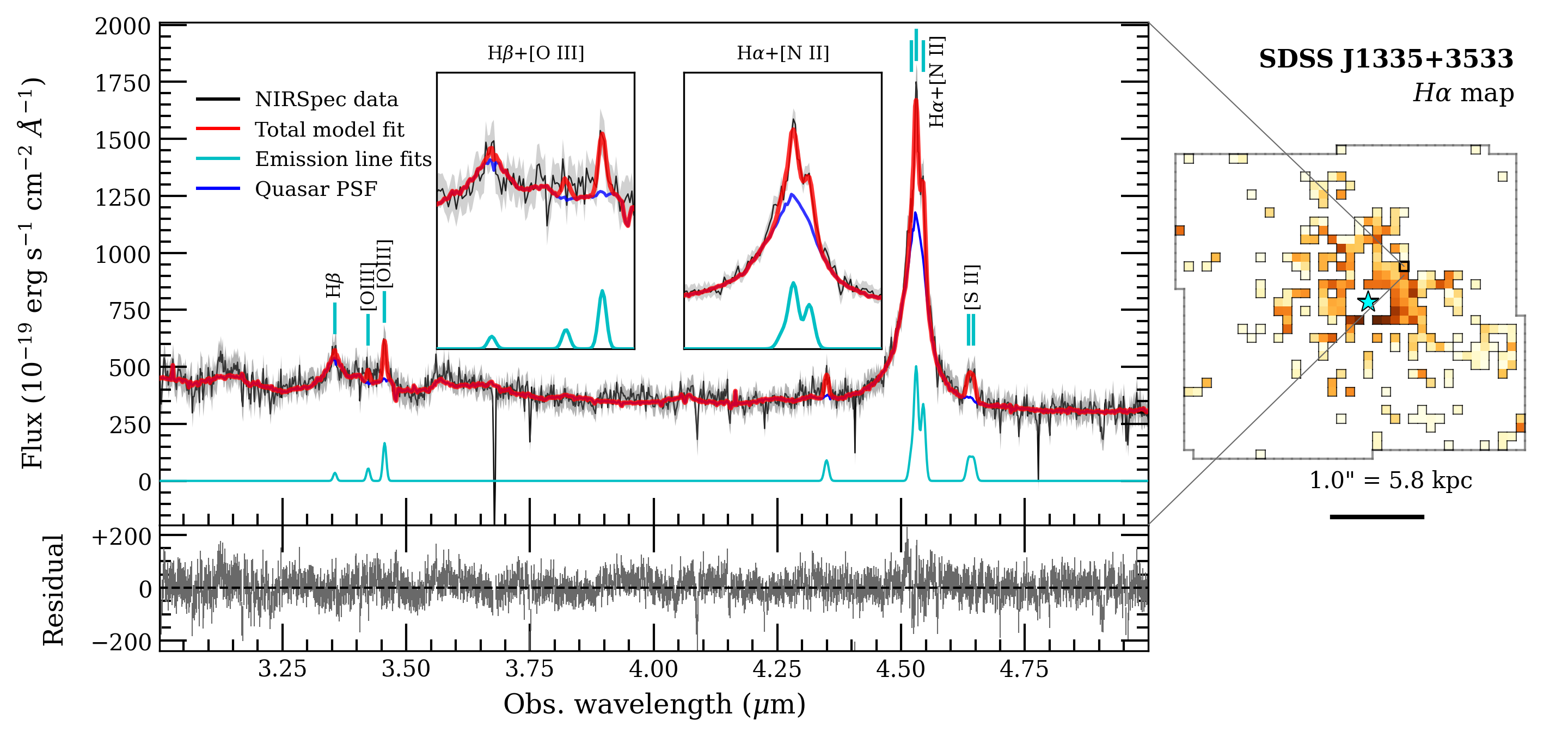}\\
    \includegraphics[width=\textwidth]{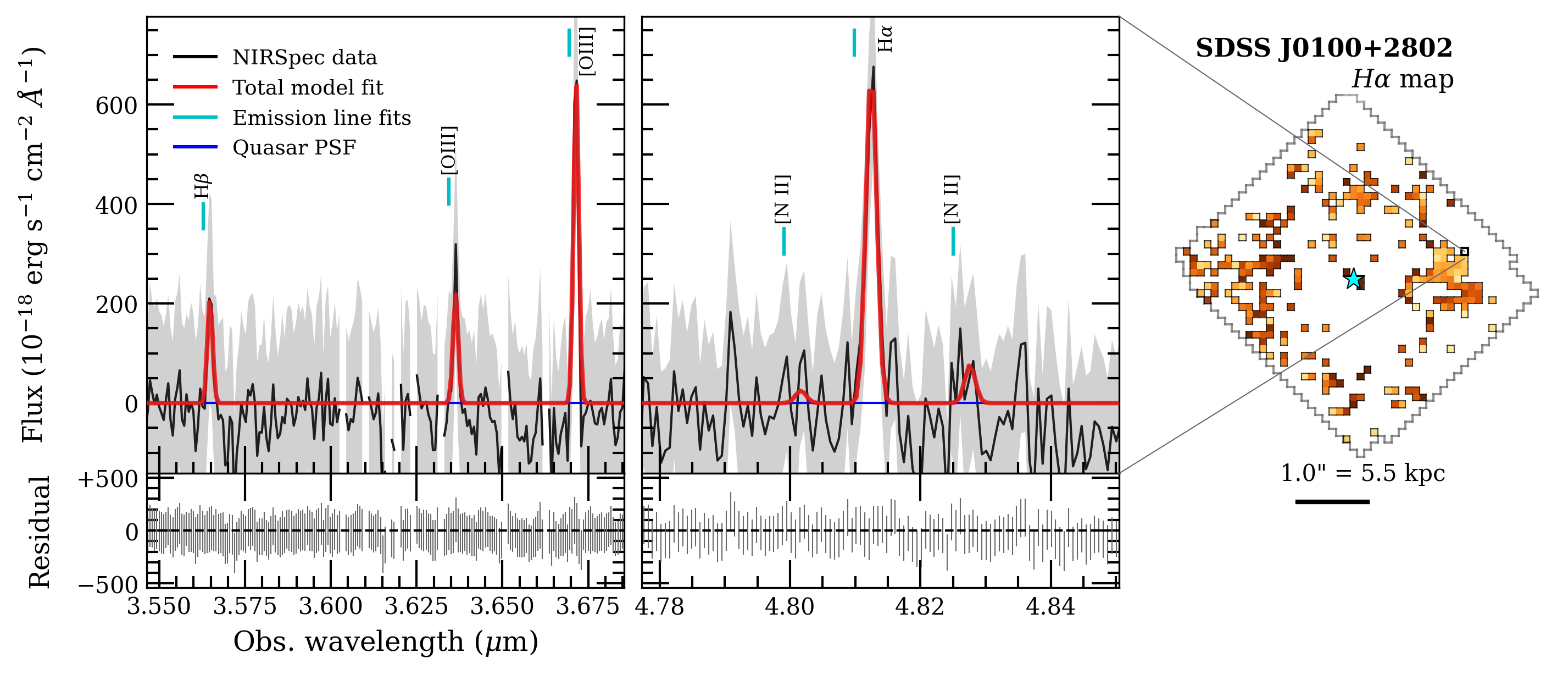}
    \end{tabular}
     \end{center}
     \vspace{-0.5 cm}
    \caption{We show sample spectral fits from select spaxels for \targA\ (top) and \targE\ (bottom). For \targE, we zoom into the narrow emission lines, which are redshifted relative to the quasar. The figure labels are the same as Figure \ref{fig:q3dspect}.}
    \label{fig:q3dspect2}
\end{figure*}

The spectral modeling was performed using the two spatial binning configurations. For targets with bright emission lines (i.e.~\targD), we used the finely binned datacube ($50\rm~mas$). For targets with fainter emission lines (\targA, \targB, \targC, and \targE), we use the coarser datacubes ($100\rm~mas$) to improve the signal-to-noise (SNR) per spatial element by about a factor of 2. For each spaxel in the entire cube, we fit the emission lines with $n=1$ or $n=2$ Gaussians (i.e.~\Ha, \Hb, \NII$\lambda\lambda 6548,6583$, \SII$\lambda\lambda 6716,6731$, \OI$\lambda6300$,  \OIII$\lambda\lambda 4959,5007$). We find that the quasars in our sample only required one Gaussian component, based on the $\chi^2$ of the line fit and visual inspection of the fit. The \OIII\ and \NII\ doublet ratios are fixed to their theoretical values of $2.98$ and $3.05$, respectively, \citep{Storey2000, Osterbrock2006}. We assume that each Gaussian component is ``kinematically tied'' \citep{Zakamska2016a} across all emission lines for a given grating setting such that at a given spaxel, the emission lines have the same line width (dispersion, $\sigma$) and line centroid. Successful detection of an emission line is set by two criteria: an integrated line intensity with $\rm SNR \geq 3$, and a line profile that is consistent with the instrumental line-spread function, sampled by at least 2 pixels, thereby excluding spurious fits to noise spikes. Although we fit for the polynomial host continuum, this component is too faint, on the order of the RMS noise ($10^{-22}~\textrm{erg}~\textrm{s}^{-1}~\textrm{cm}^{-2}~\textrm{\AA}$), to be considered in the final fit. This is not surprising, considering that detecting the host continuum is extremely difficult even at cosmic noon \citep[][]{ChenYC2025}. In Figures \ref{fig:q3dspect} and \ref{fig:q3dspect2} we show sample spectra and the best-fit \qdfit\ models (quasar continuum and PSF-subtracted emission lines) selected from spaxels associated with regions of exceptional properties. 


\subsection{Emission line maps}\label{sec-specAnaly-line}
\begin{figure*}
    \begin{center} 
    \includegraphics[width=0.7\textwidth]{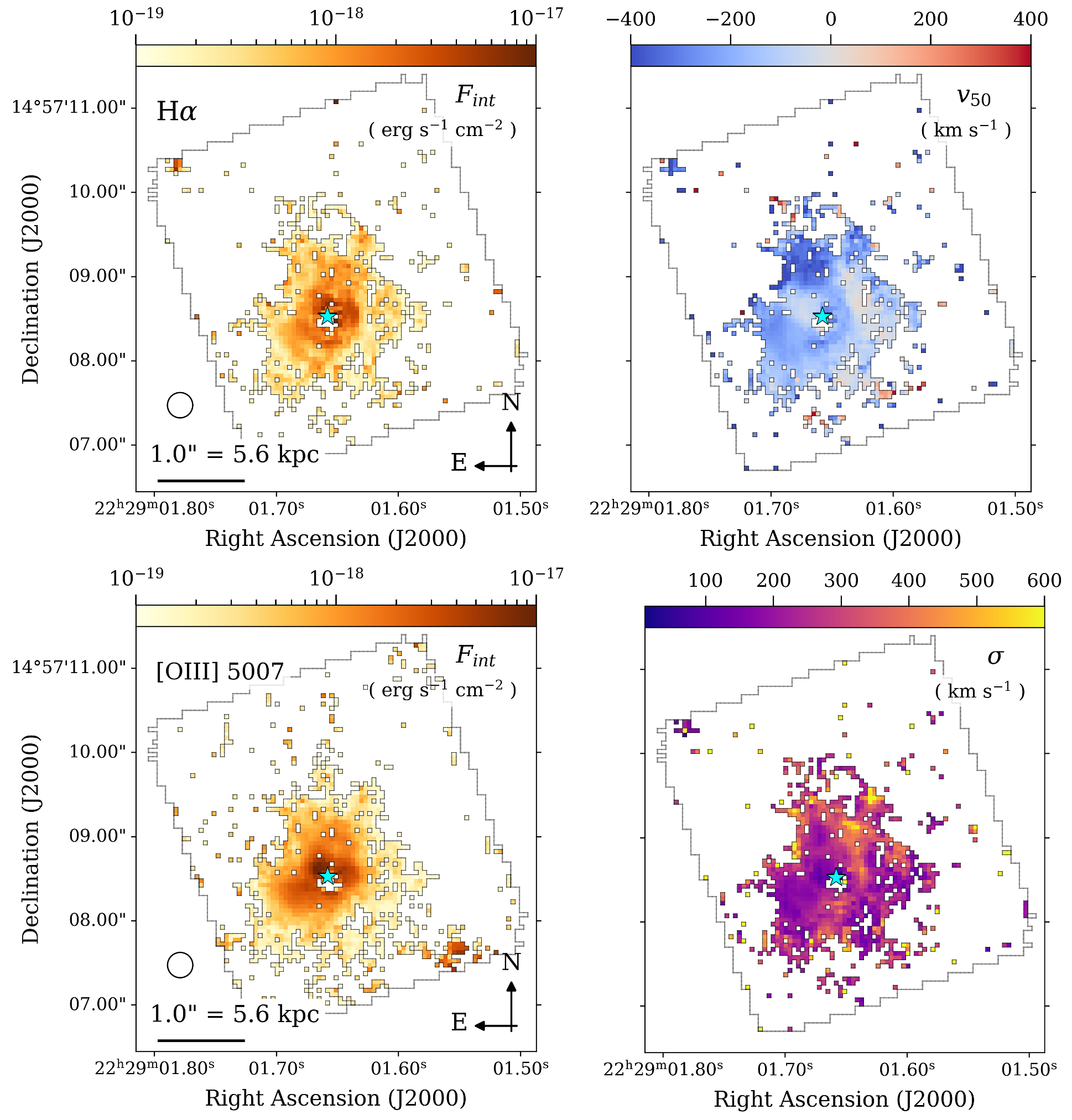}
    \end{center}
     \vspace{-0.5 cm}
     \caption{We show the moment maps for the \Ha\ and \OIII\ emission in \targD, binned at 50 mas resolution, fulfilling our detection criteria (see Section \ref{sec-specAnaly-q3d}). The integrated intensity maps are shown in log-scale for \Ha\ (top left) and \OIII\ (bottom left). Since the narrow line kinematics are mostly consistent, we show the \OIII\ velocity maps: the velocity offset (top right) and velocity dispersion (bottom right) maps are shown in linear scale. The cyan star indicates the location of the central quasar. The gray outer border indicates the NIRSpec detector edge. We obtain identical results with the coarsely binned 100 mas data. We indicate the \qdfit-derived PSF size with a $r\approx0.15''$ circle.}
    \label{fig:map-j2229}
\end{figure*}

\begin{figure*}
    \begin{center} 
    \includegraphics[width=0.95\textwidth]{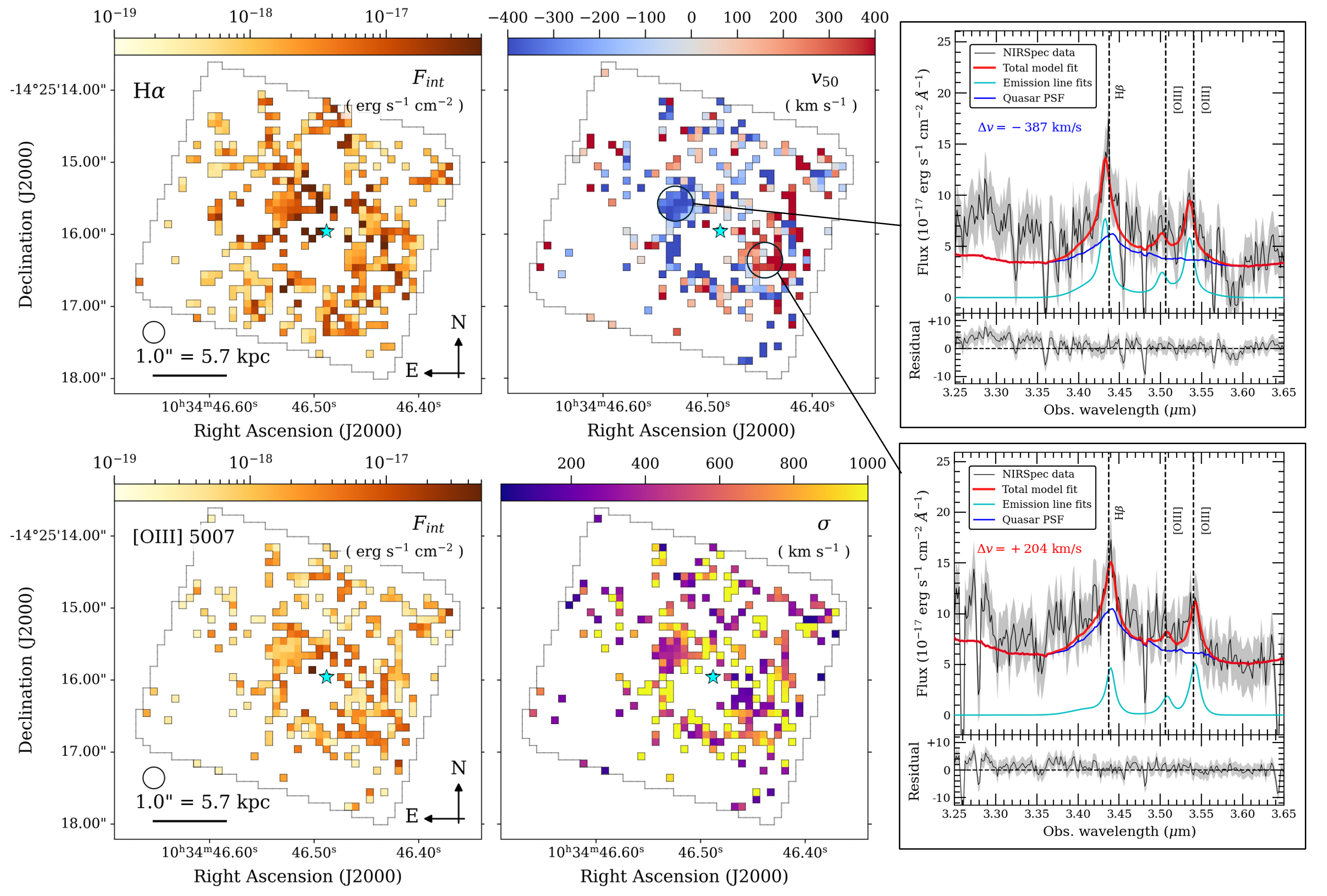}
     \end{center}
      \vspace{-0.5 cm}
     \caption{The \Ha\ (top row) and \OIII\ (bottom row) moment maps for \targB\ binned at 100 mas resolution. {The two circular apertures indicate the regions from which the spectra are extracted to illustrate the observed velocity gradient. The corresponding [OIII] spectra are shown in the accompanying panels, highlighting the velocity offset between the two regions. The vertical dashed lines indicate the wavelengths corresponding to the systemic redshift of the quasar.} }
    \label{fig:map-j158}
\end{figure*}

\begin{figure*}
    \begin{center} 
    \includegraphics[width=0.7\textwidth]{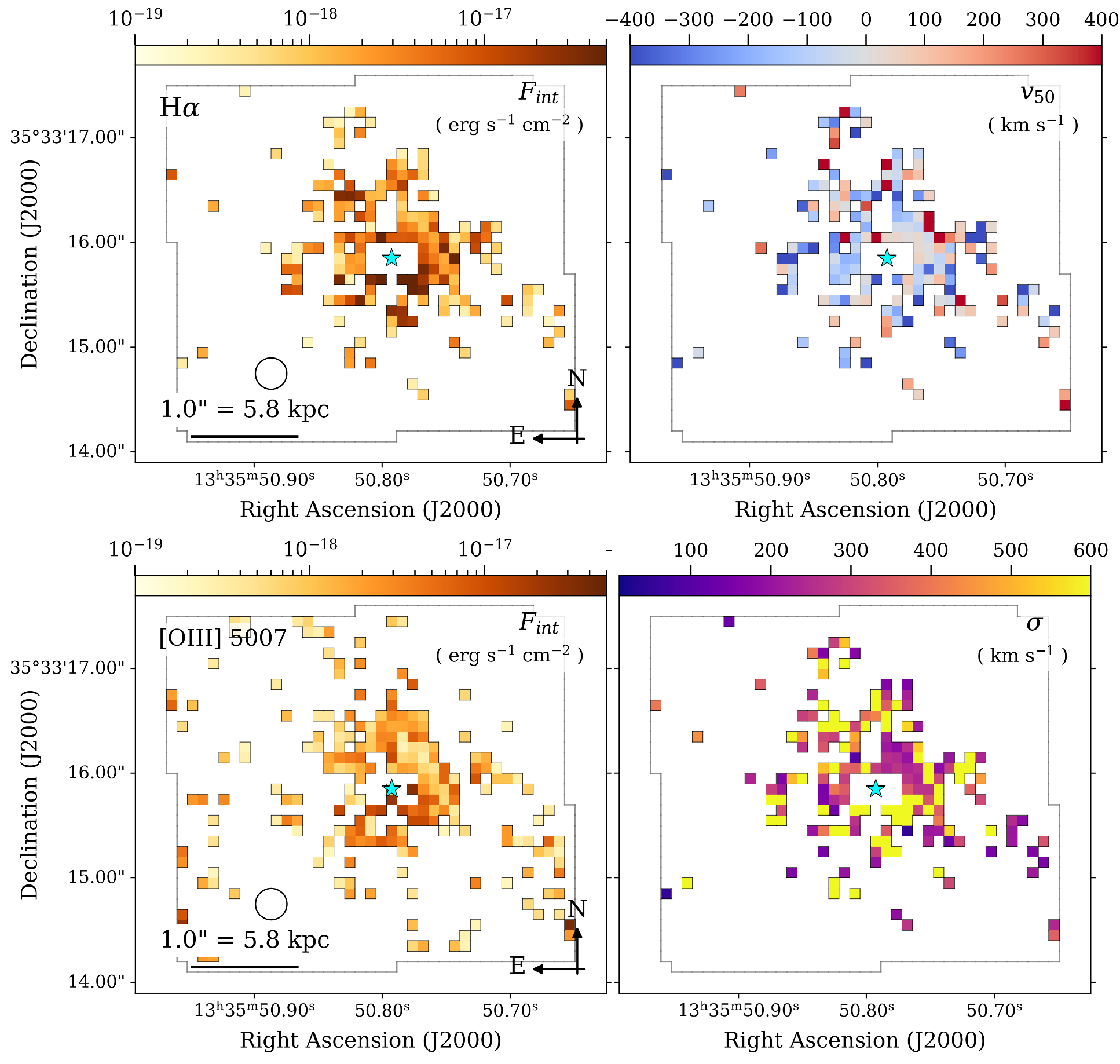}
     \end{center}
      \vspace{-0.5 cm}
     \caption{The \Ha\ (top row) and \OIII\ (bottom row) moment maps for \targA\ binned at 100 mas resolution.}
    \label{fig:map-j1335}
\end{figure*}

\begin{figure*}
    \begin{center} 
    \includegraphics[width=0.7\textwidth]{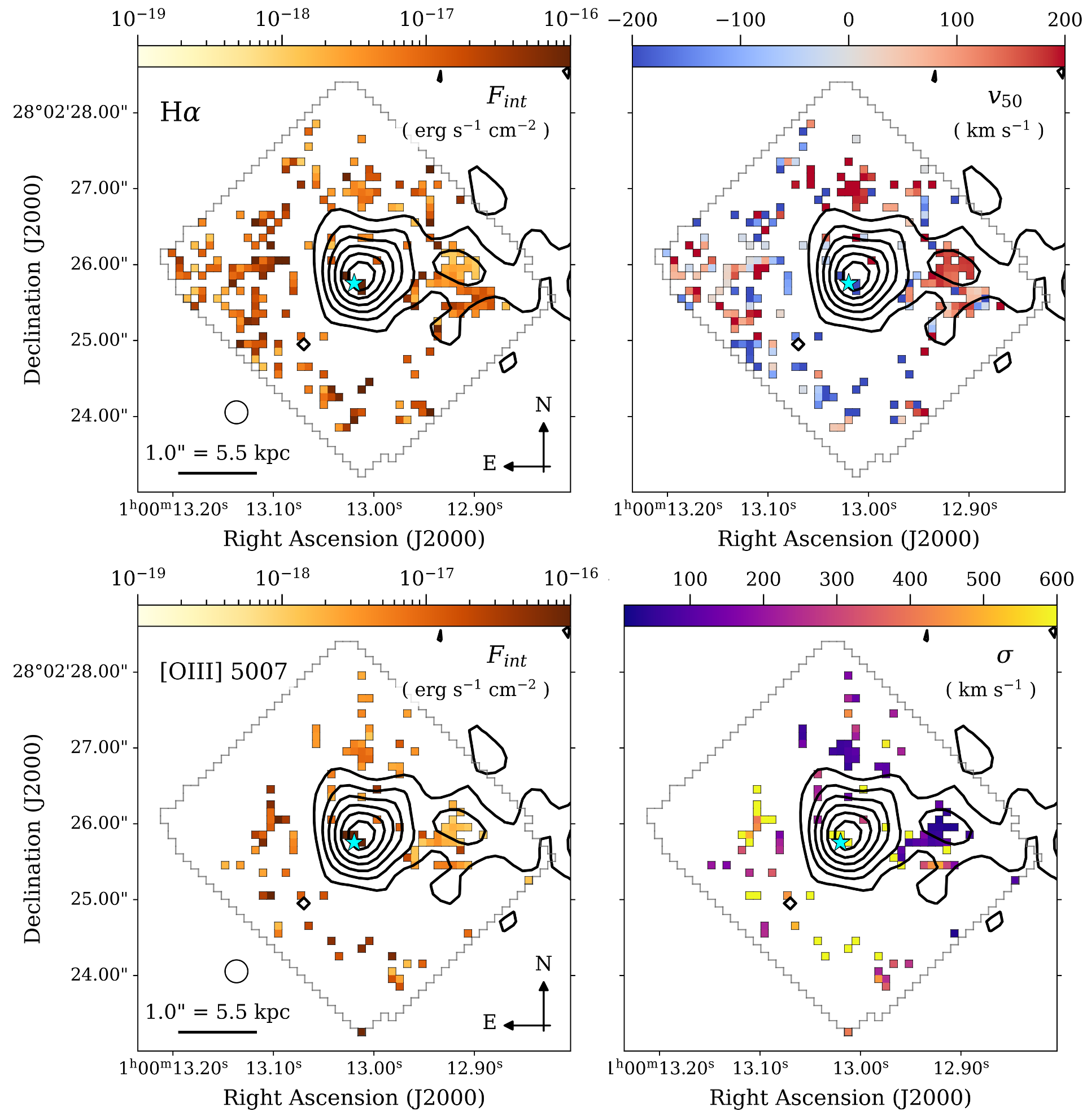}
     \end{center}
      \vspace{-0.5 cm}
     \caption{The \Ha\ (top row) and \OIII\ (bottom row) moment maps for \targE\ binned at 100 mas resolution. Two redshifted narrow line emitters are identified, as labeled. {The black contours show the archival} ALMA [CII] emission \citep{Tripodi2024} integrated over velocities from $+110$ to $+240\rm~km~s^{-1}$ relative to the systemic velocity with $1\sigma$ contours.}
    \label{fig:map-j0100}   
\end{figure*}

We show the PSF-subtracted integrated line intensity map ($F_{int}$), the line centroid shift ($v_{50}$), and velocity dispersion ($\sigma$) for 
\targD\ (Figure \ref{fig:map-j2229}),
\targB\ (Figure \ref{fig:map-j158}),
\targA\ (Figure \ref{fig:map-j1335}), and
\targE\ (Figure \ref{fig:map-j0100}).
The integrated intensity is calculated from the best-fit Gaussian model: $F_{int}=F_{pk} \times \sigma \sqrt{2\pi}$. The gray border in each map indicates the NIRSpec IFU FOV. 

The integrated line maps reveal that the ionized gas, traced with \Ha\ and \OIII, exhibits a wide range of morphologies. Four of the five sources show extended emission, defined as the emission remaining after subtracting the spatially-unresolved quasar component, while we do not find any significant extended emission in the remaining one (\targC). Among the four with extended emission, two (\targA\ and \targD) have relatively compact morphology contained within $r<1''$ (about $\rm5.8~kpc$), one likely older quasar, \targB, (for detailed discussion on \targB, see \citealt{Durovcikova2025c}) shows diffuse emission that fills the detector FOV, and possibly beyond, and one (\targE) shows distinct clumps that are likely associated with companion galaxies. We focus our analysis on the four quasars with sufficient detection of extended ionized emission.

\section{Results}\label{sec-results}
\subsection{Gas kinematics}
In addition to the spatial extent and morphology of the extended ionized gas, we also observe a diversity in the velocity structures of the gas. Interestingly, the detected gas generally exhibits relatively narrow line widths ($\sigma\sim200-300\rm~km~s^{-1}$). Of the four objects with clear detection of extended gas, one shows no clear velocity structure (\targA, see Fig.~\ref{fig:map-j1335}), whereas the others show a range of kinematic and morphological features, which we describe below.

\targD\ in Figure \ref{fig:map-j2229} appears to trace a U-shaped structure of predominantly blueshifted gas (up to $-300\rm~ km~s^{-1}$) surrounding the quasar with additional redshifted gas to the west. Unlike the blueshifted gas, the redshifted structure has a higher velocity dispersion, reaching $\sigma\sim500\rm~km~s^{-1}$. In general, the velocity field in \targD\ is irregular and lacks a smooth gradient, suggesting turbulent dynamics, possibly tracing streams from past interactions of a merger. On the other hand, \targB\ in Fig.~\ref{fig:map-j158} shows a velocity gradient along the east-west direction: up to $-400\rm~km~s^{-1}$ to the northeast and up to $+400\rm~km~s^{-1}$ to the southwest. {This velocity gradient is observed across an extended region spanning approximately $r\approx8.5\rm~kpc$ along the northeast and southwest directions.} Unfortunately, the kinematics of the nuclear regions ($r<0.5''$) are less certain due to the dominance of the unresolved quasar PSF emission. Lastly, \targE\ in Fig.~\ref{fig:map-j0100} has two narrow-line-emitting companions: one to the north ($r\sim1.3''$, 7.2 kpc) and another to the west ($r\sim1.5''$, 8.3 kpc). Each clump has a bulk velocity of about $+200\rm~km~s^{-1}$, possibly in an ongoing merger or interaction. We refer to Section \ref{sec-discuss} for the interpretation of the observed kinematics.

\subsection{Line ratio diagnostics}\label{sec-results-ionize}

\begin{figure*}
    \begin{center} 
     \includegraphics[width=0.98\textwidth]{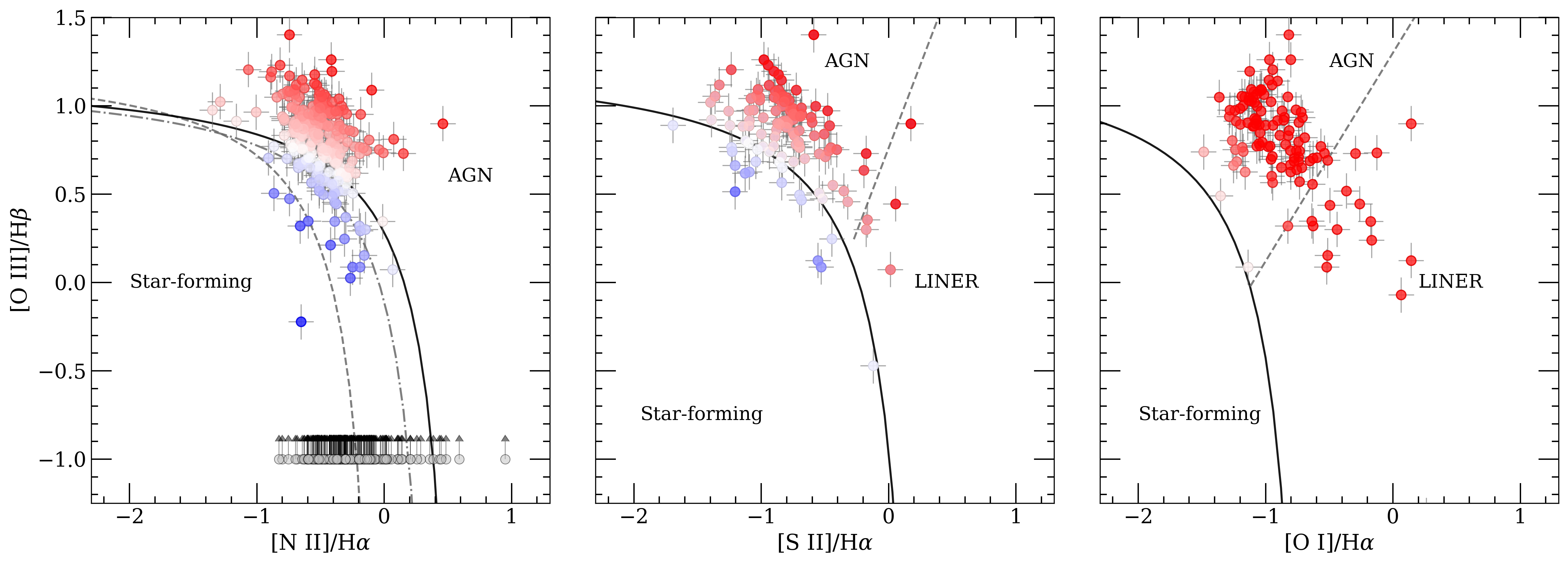}\\
     \includegraphics[width=0.98\textwidth]{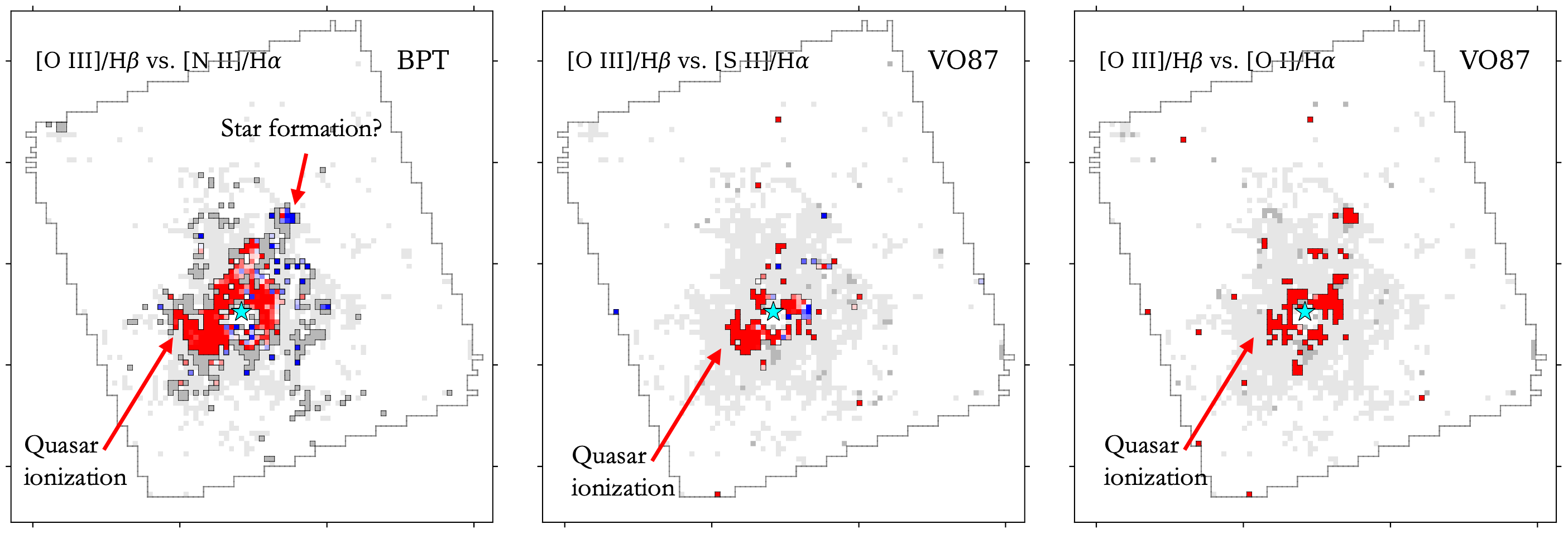}
     \end{center}
      \vspace{-0.5 cm}
     \caption{We show the spatially-resolved BPT and VO87 diagrams for \targD: \OIIIHb\ vs.~\NIIHa\ (top left), \OIIIHb\ vs.~\SIIHa\ (top center), and \OIIIHb\ vs.~\OIHa\ (top right). We show three lines separating ionization due to star formation (blue gradient) and AGN photoionization (red gradient): the $z=3.5$ \citep{Kewley2013b} model in solid black line, the \citep{Kewley2001} model in dashed gray line, and the maximal theoretical and empirical starburst boundary line \citep{Kauffmann2003} in dash-dot gray at $z\sim0$. We also show the spatial distribution of the line ratio (bottom row) color-coded by the red/blue BPT and VO87 delineations in the top panel. The light gray background outlines the regions of the \Ha\ emission, but insufficient \NII\ emission. The dark gray regions indicate areas with weak \Hb\ emission, but sufficient \OIII\ and \NII\ detection, indicating high-ionization}.
    \label{fig:BPT-j2229}
\end{figure*}

\begin{figure*}
    \begin{center} 
    \includegraphics[width=0.7\textwidth]{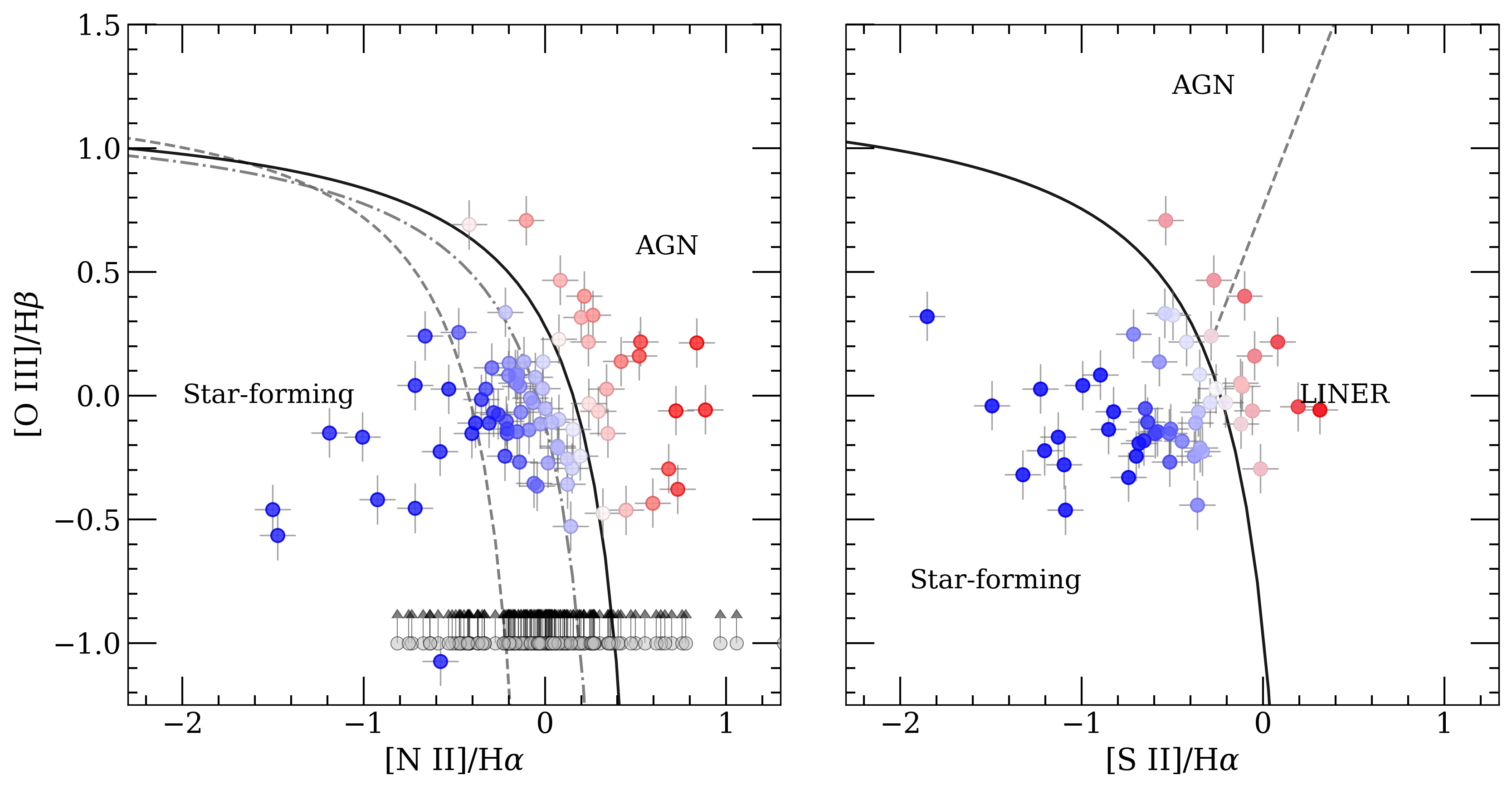} \\
     \includegraphics[width=0.7\textwidth]{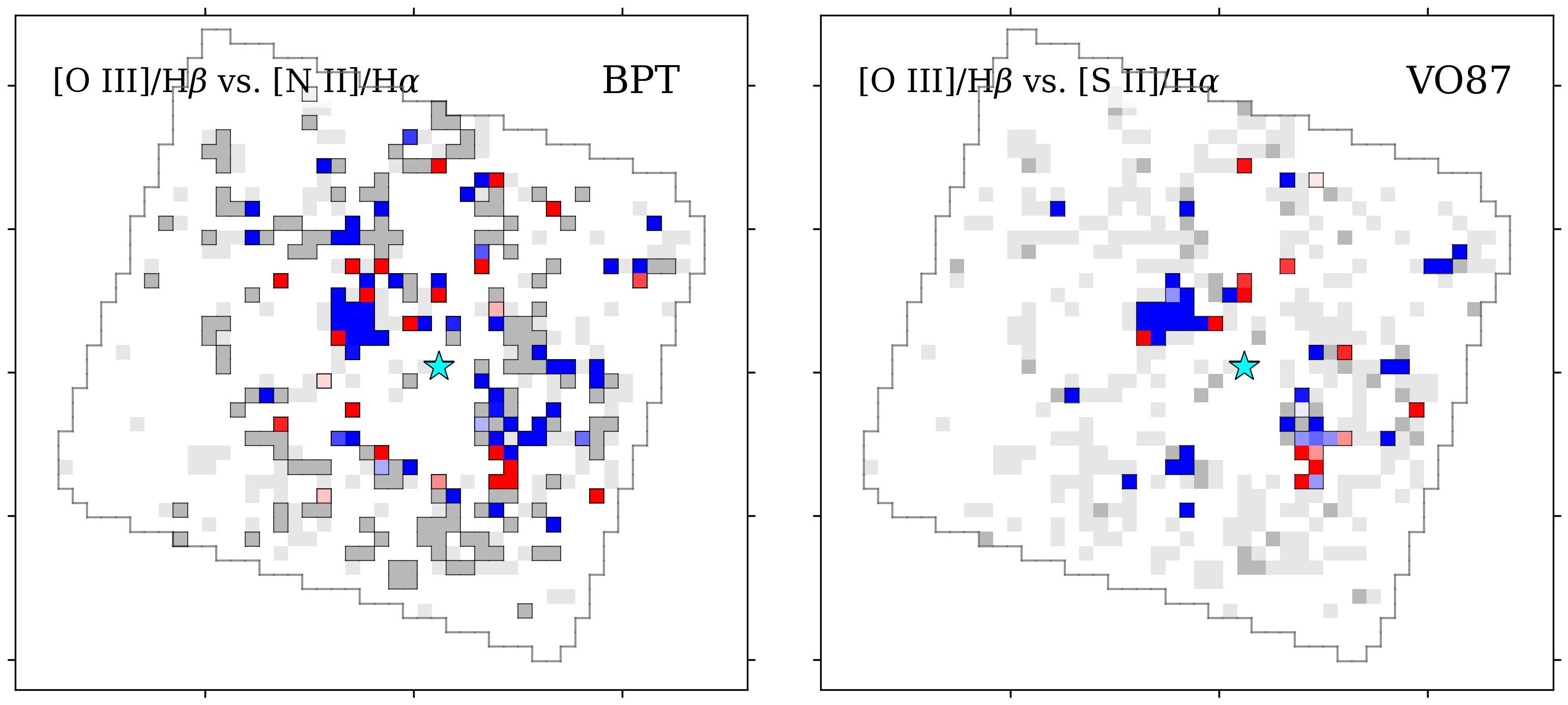}
     \end{center}
      \vspace{-0.5 cm}
     \caption{The spatially-resolved line ratio diagnostics and distribution for \targB. }
    \label{fig:BPT-j158}
\end{figure*}

\begin{figure*} 
    \begin{center} 
    \includegraphics[width=0.98\textwidth]{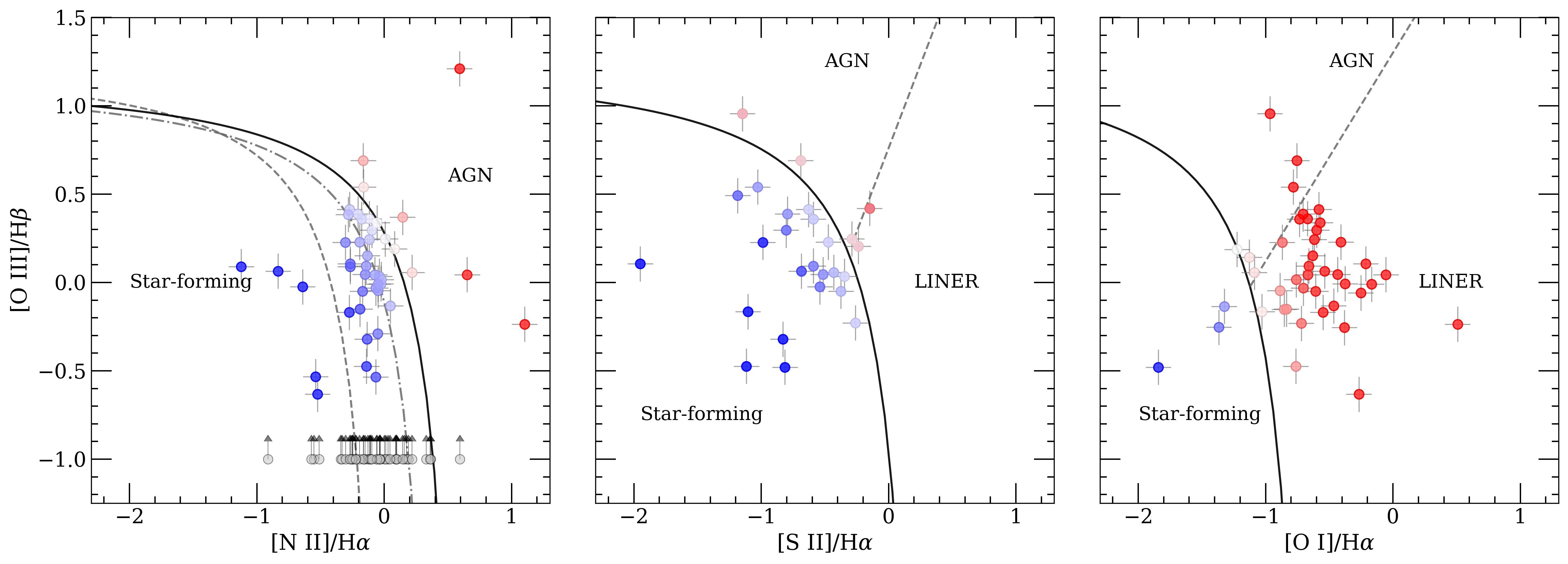}\\
     \includegraphics[width=0.98\textwidth]{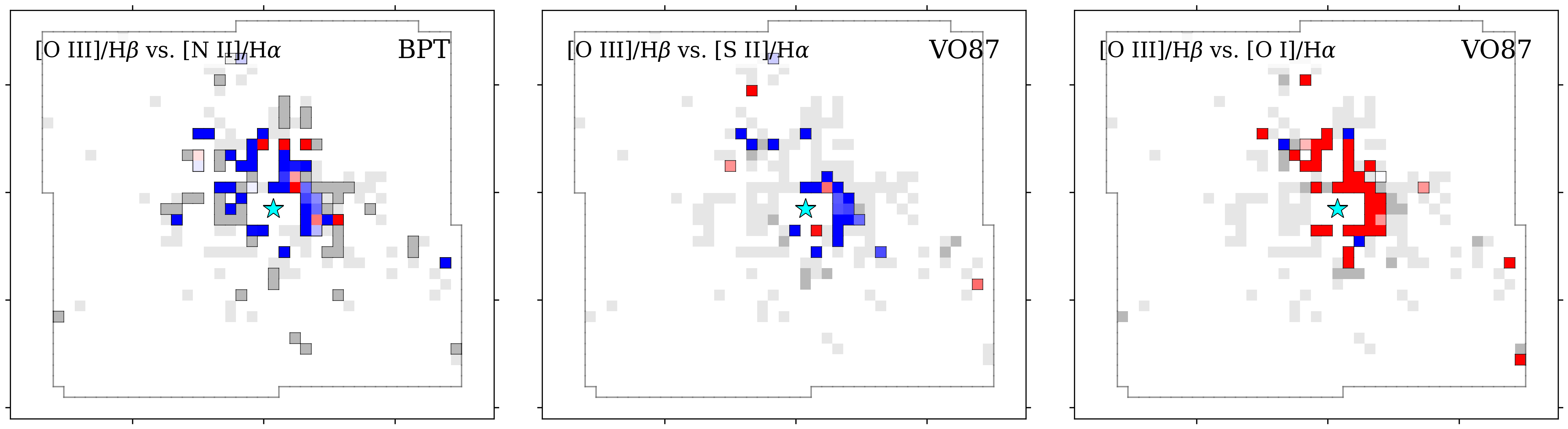}
     \end{center}
      \vspace{-0.5 cm}
     \caption{The spatially-resolved line ratio diagnostics and distribution diagrams for \targA. }
    \label{fig:BPT-j1335}
\end{figure*}

\begin{figure*}
    \begin{center} 
    \begin{tabular}{cc}
      \includegraphics[width=0.4\textwidth]{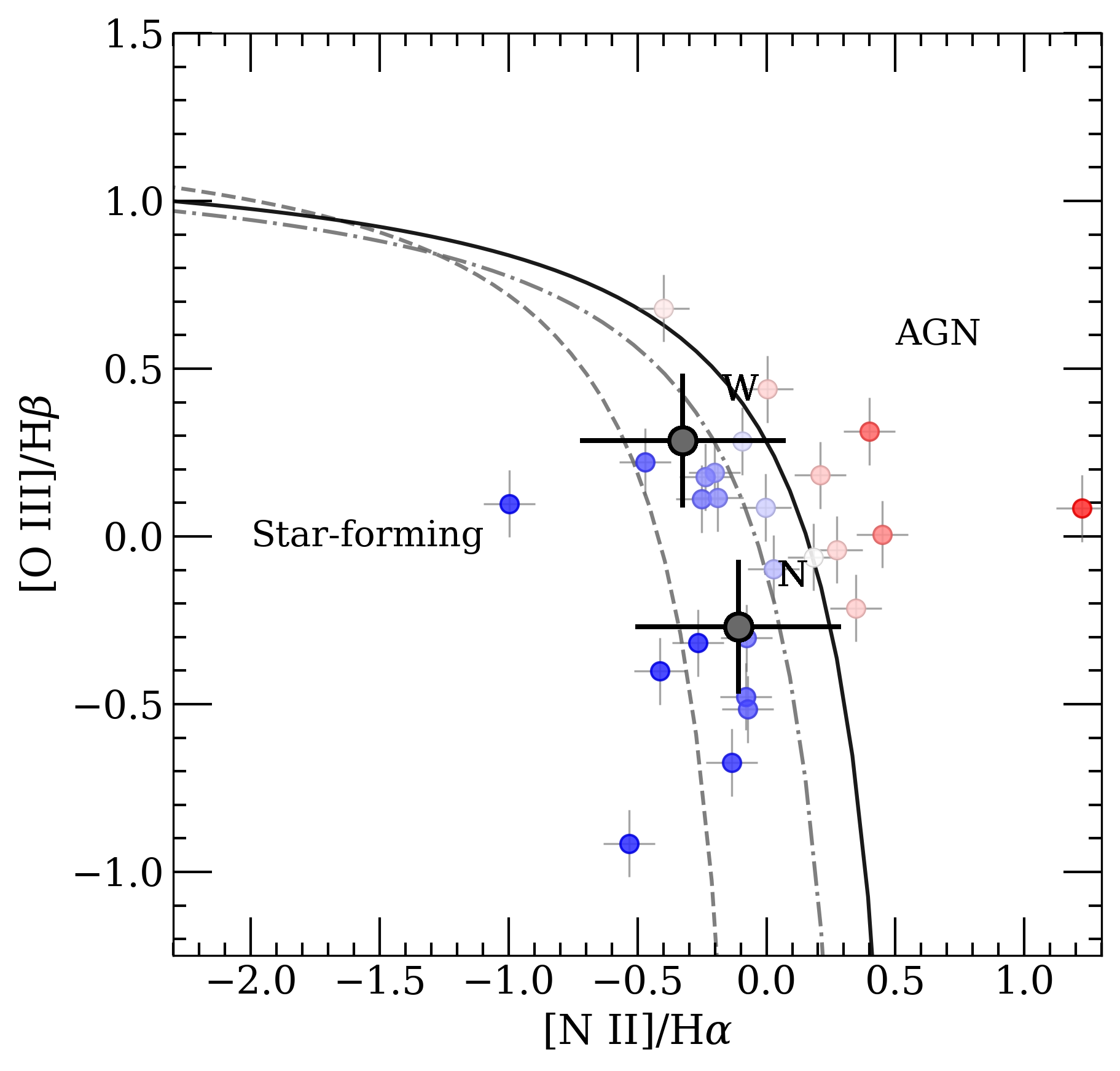}   &  
      \includegraphics[width=0.4\textwidth]{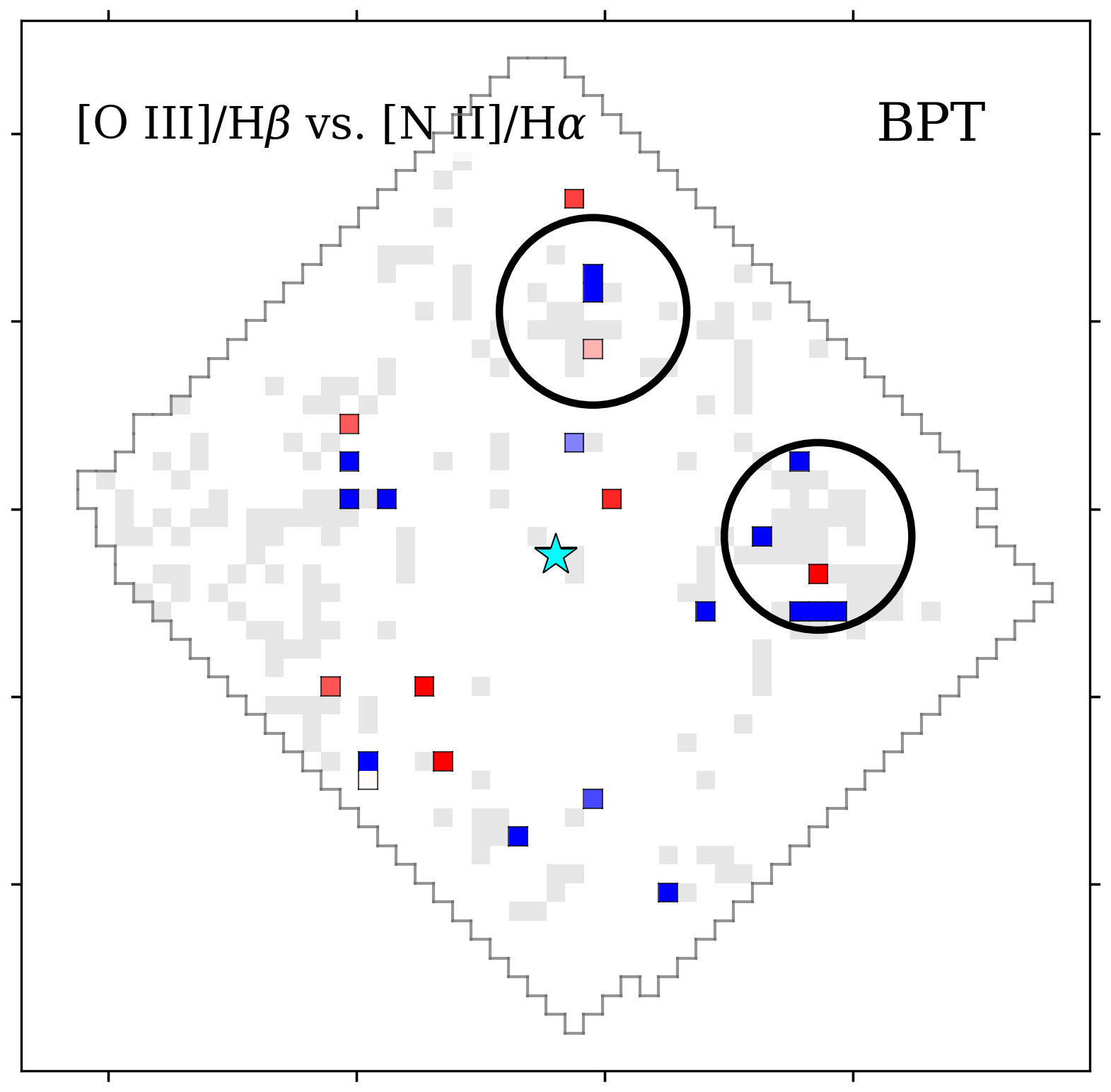}
    \end{tabular}
     \end{center}
     \caption{The spatially-resolved line ratio diagnostics (left) and distribution diagram (right) for \targE. Due to the patchy detection of the emission lines, we integrate the line fluxes at regions around the companions to the north and west and calculate the respective line ratios, indicated on the BPT plot (left). The uncertainty in the line ratios is largely driven by the weak detection of \NII.}
    \label{fig:BPT-j0100}
\end{figure*}

To investigate the ionization mechanisms of the diffuse gas, we use optical line ratio diagnostics: \NIIHa\ vs.~\OIIIHb\ (BPT; \citealt{Baldwin1981}), \SIIHa\ vs.~\OIIIHb, and \OIHa\ vs.~\OIIIHb\ (VO87; \citealt{Veilleux1987}). Based on the best-fit \qdfit\ line models, we plot the BPT and VO87 line ratio measurements and compare with the theoretical lines delineating photoionization by star formation, quasar, and LINER emission in Figures \ref{fig:BPT-j2229}, \ref{fig:BPT-j158}, \ref{fig:BPT-j1335}, and \ref{fig:BPT-j0100}. {We include only spaxels where the relevant emission lines satisfy the detection criteria outlined in Section~\ref{sec-specAnaly-q3d} ($\rm SNR \geq 3$).} We adopt three lines: the classic $z=0$ line \citep{Kauffmann2003} and the \citet{Kewley2001} and \citet{Kewley2013b} lines at $z=3.5$ to account for the effects of the harder ionization spectra, lower gas and stellar metallicity and denser interstellar medium of early host environments \citep[e.g.][]{Sanders2015,Strom2017, Strom2018, Sanders2023}. 

Of the four targets considered in this analysis, only one target (\targD) shows clear quasar photoionization dominating the host environment. As shown in the nuclear quasar spectra (Figure \ref{fig:aperspect}) and the \qdfit\ model of the extended gas (Figure \ref{fig:q3dspect}), \targD\ is the only quasar in the sample with bright narrow \OIII\ emission, suggesting high ionization. The spatially resolved BPT maps in Figure \ref{fig:BPT-j2229} that show elevated \OIIIHb\ and suppressed \NIIHa\ suggest that quasar photoionization dominates the observed gas eastward of the quasar (shown in red), although pockets of star formation in the west are detected (shown in blue).

On the other hand, the other three quasars (\targB, \targA, and \targE) with weak narrow line emission are consistent with lower \OIIIHb\ values, indicating low ionization. {Although the observed [NII]/\Ha\ ratios exhibit some scatter, the ionization conditions are predominantly consistent} with star formation, highlighted as blue regions in Figures \ref{fig:BPT-j158}, \ref{fig:BPT-j1335}, and \ref{fig:BPT-j0100}. In \targE, this includes two spatially distinct \OIII-emitting, star-forming regions at a projected distance of around $1.5''$ ($\sim7\rm~kpc$). 

We also have tentative detection of \OI\ and \SII\ emission in two of the star-forming sources (\targB\ and \targA). Enhanced \SIIHa\ and \OIHa\ line ratios suggest the presence of LINER ionization, which has been attributed to a range of mechanisms including low-luminosity AGNs, evolved stars, and shocks, potentially connected to feedback \citep[e.g.][]{Filippenko2003, Ho2008}. However, the SNR of the \OI\ and \SII\ emission in these targets is low. The conservative interpretation is that the extended gas has mixed ionization, mostly from star formation and some contribution from the quasar.

\begin{table*}
\centering
\caption{Summary of the integrated \Ha\ flux and luminosity, associated with star formation, the calculated SFR, and oxygen abundance metallicity calculated from \NIIHa\ line ratio. We also compare these SFR values with those derived from ALMA \CII\ and dust continuum measurements \citep{Willott2015,Eilers2020,Tripodi2023}, if known. Based on the $\rm 12+\log(O/H)$ metallicity measurements, we estimate $M_{*}$ using the \cite{Faisst2026} MZR. * We quote the $M_{*}$ estimate  for \targE\ from \cite{YueM2024b}.} 

\small
\setlength{\tabcolsep}{1pt}

\label{tab:sfr} 
\begin{tabular}{lccccccccc}
\hline
Target  & 
$F_{H\alpha}$& 
$L_{H\alpha}$& 
$\textrm{SFR}_{H\alpha}$ & 
$\rm 12+\log(O/H)$ & 
$\mathrm{SFR}_{[\mathrm{C\,II}]}$ &
$\rm SFR_{dust}$ & 
\HaHb & 
\NIIHa\ & 
$\log(M_{*}/M_{\astrosun})$  \\

-  & ($\rm erg~s^{-1}~cm^{-2}$) & ($\rm erg~s^{-1}$) & ($M_{\astrosun}\rm~yr^{-1}$) & - & ($M_{\astrosun}\rm~yr^{-1}$)& ($M_{\astrosun}\rm~yr^{-1}$) & - & - &-\\
\hline
SDSS J0100$+$2802   & $1.4\times10^{-16}$ & $6.1\times10^{43}$ & -    & - & -& $265\pm32$ & $3.0\pm1.6$ & -& $<11.58^*$\\
PSO J158$-$14       & $1.8\times10^{-15}$ & $7.3\times10^{44}$ & $3800$ & $8.7\pm 0.3$ & 2260  & 1420 & $2.8\pm1.7$  &$-0.09\pm0.65$ & $12.5^{+0.3}_{-2.1}$\\
SDSS J1335$+$3533   & $6.6\times10^{-16}$ & $2.5\times10^{44}$ & $270$  & $8.6\pm 0.2$ & - & -& - &$-0.31\pm0.4$ &$11.9^{+2.3}_{-1.3}$\\
CFHQS J2229$+$1457  & $1.4\times10^{-16}$ & $6.1\times10^{43}$ & $330$  & $8.3\pm 0.2$ & 60& 230 & $3.7\pm1.7$ & $-0.96\pm0.4$ & $10.15^{+1.1}_{-0.9}$\\
\hline
\end{tabular}
\end{table*}

\subsection{Star forming properties}\label{sec-results-sfr}
The line ratio diagnostics reveal that the diffuse gas around our quasars is dominated by star formation. First, we measure the spatially-resolved Balmer decrement (the \HaHb\ line ratio), which is used to determine the dust extinction. We find that the \HaHb\ ratio is consistent with $2.98$ within $1\sigma$ uncertainty, suggesting that there is no widespread dust extinction in any of the targets. We list the mean \HaHb\ values of each target in Table \ref{tab:sfr}. 

Based on this, we use \Ha\ as a tracer to calculate the star-formation rate (SFR; $M_{\astrosun}~\rm yr^{-1}$). Using the BPT and VO87 diagrams (see Section \ref{sec-results-ionize}), we identified the star-forming regions on a spaxel-by-spaxel basis, extracted the \Ha\ flux from these regions, and integrated the line flux to derive the total \Ha\ flux and luminosity. We calculate the corresponding SFR using the empirically derived conversion from the observed \Ha\ luminosity \citep{Kennicutt1998}, assuming Case B recombination at $T_e=10^4\rm~K$ and $n_e\approx100\rm~cm^{-3}$,
\begin{equation}
    \textrm{SFR} = 5.37\times10^{-42} \times L_{H\alpha}.
    \label{eq:sfrHa}
\end{equation}

Although we use line-ratio diagnostics to separate ionization from quasar photoionization and star-formation, the residual quasar emission following the PSF subtraction may still contribute to the measured \Ha\ flux. As this contribution cannot be robustly estimated, the \Ha-derived SFR may be overestimated. With the exception of \targB, the typical SFR is on the order of a few hundred $M_{\astrosun}~\rm yr^{-1}$. We also find that the optical \Ha-derived SFR estimates are roughly consistent with the far-infrared-derived SFR estimates from the ALMA \CII\ and dust continuum measurements \citep{Willott2015, Eilers2020, Tripodi2023}. We summarize the measured \Ha\ flux, luminosity, SFR estimates, and the ALMA comparisons in Table \ref{tab:sfr}. 

In addition to measuring the SFR, we measure the metallicity of the star-forming regions. Since most of these targets have weak \OIII$\lambda\lambda 4959,5007$ emission lines, which are ideal for direct metallicity measurements, we instead use the \NIIHa\ ratio to calculate the oxygen-hydrogen abundance. Assuming that $\rm N/O$ traces $\rm O/H$, we use the locally-derived, empirical \cite{Marino2013} relation: 
\begin{equation}
    \rm 12+\log(O/H)=8.743+0.462\log([\textrm{N}~\textsc{ii}]/H\alpha),
    \label{eq:metalOH}
\end{equation}
which represents an effective oxygen abundance for relative comparison. We selected the same line-ratio-selected, star-forming spaxels to measure the \NIIHa\ ratio and convert to metallicity, tracing $\rm O/H$ abundances. We then calculate the median value to determine the global $\rm 12+\log(O/H)$ abundances in each target. We summarize the metallicity estimates in Table \ref{tab:sfr}. We find that all of our targets have similar $\rm O/H$ abundances ranging from $8.3\pm0.3$ to $8.7\pm0.5$, which corresponds to sub-solar $0.8~Z_{\astrosun}$ metallicity. We note the caveat that locally derived metallicities may not be strictly applicable to $z\sim6$ quasar hosts due to evolving ionization conditions and large scatter in $\rm N/O$ ratios; so it is likely that $\rm 12+\log(O/H)$ values are overestimated \citep[e.g.][]{Khostovan2025,Schaerer2026}. For comparison, recent JWST observations have found moderately enriched galaxies with a wide range of abundances, between 7.4 and 8.6 \citep[e.g.][]{Harikane2023b,Burgarella2025,Decarli2024}. 

Assuming the mass-metallicity relation (MZR) for main sequence galaxies at $z=4-6$ \citep{Faisst2026},
\begin{equation}
\begin{split}
    12+\log(\mathrm{O/H}) ={}&
    (-0.02\pm0.02)
    \left[\log(M_{*}/M_{\astrosun})\right. \\
    &\left. -(15.25\pm7.41)\right]^2
    +(8.82\pm0.97).
\end{split}
\label{eq:mzr}
\end{equation}
we estimate the stellar mass associated with the quasar host galaxies. Since $\rm 12+\log(O/H)$ is likely over-estimated, we likewise obtain an upper limit to the host stellar mass, as shown in Table \ref{tab:sfr}. Based on this estimate, we find that host galaxies are massive, reaching $10^{11}~M_{\astrosun}$. These values are roughly consistent with quasar host masses at this epoch \citep[e.g.][]{DingX2023,YueM2024b}. 

\section{Discussion}\label{sec-discuss}
\subsection{Signs of feedback or lack thereof}\label{sec-discuss-feedback}

We have presented the integrated emission line maps and the associated gas kinematics, revealing a range of morphologies and velocity structures. Despite the diversity, the quasars also exhibit notable similarities: the ionized gas consistently has narrow line widths ($\sigma\sim200\rm~km~s^{-1}$) and line ratios that are predominantly associated with star formation. Thus, it appears that none of the observed quasars exhibit spectral features that are typically associated with quasar-driven outflows, such as extended, fast-moving broad and blue-shifted emission lines. Such outflows seen in quasars with similar bolometric luminosity and at similar epochs are associated with velocities reaching $\sigma\sim1000\rm~km~s^{-1}$ \citep[e.g.][]{Marshall2023,LiuW2025b,LiuW2026}. In particular, \cite{LiuW2026} detect extreme galaxy-scale outflows in 6 of 27 luminous quasars at $z\sim5-6$, suggesting that such outflows are not uncommon in the early universe.

Assuming that all of the observed \OIII\ emission arises from an outflow, the integrated luminosity is $L_{\OIII}\sim10^{44}\rm~erg~s^{-1}$ with $\rm FWHM\sim500-1000\rm~km~s^{-1}$, which yields ionized gas mass outflow rates of only $\sim5-10~M_{\odot}~\rm yr^{-1}$. This is substantially lower than those inferred for typical and the most powerful quasar-driven outflows at $z>6$ \citep[e.g.][]{Marshall2023,LiuW2025b}. Since a significant fraction of the ionized emission likely arises from star formation, the actual outflow rates may be even smaller, further supporting the absence of strong quasar-driven outflows in our sample.

In fact, \targD\ is the only target that shows extended gas associated with significant quasar photoionization (Figures \ref{fig:map-j2229} and \ref{fig:BPT-j2229}). However, the predominantly blueshifted, quasar-photoionized gas exhibits only moderate line widths. Conversely, the region with broader emission lines, reaching $\sigma\sim500\rm~km~s^{-1}$, is only mildly redshifted ($<100\rm~km~s^{-1}$), and its line ratios do not provide clear evidence for dominant quasar photoionization; instead the high \OIIIHb\ {together with weak \NIIHa\ is consistent with star-forming gas. Taken together, the velocity structures do not support either a fast-moving quasar-driven outflow or ordered rotation in \targD. Although we cannot rule out the presence of a mild gas outflow, the likely interpretation is that of dispersion-dominated gas.

Despite the lack of fast-moving gas around these quasars, we have a tentative detections of \OI\ and \SII\ emission in \targA, \targB, and \targD, as indicated in Figures \ref{fig:q3dspect} and \ref{fig:q3dspect2}. Enhanced \OIHa\ ($-0.5$ for \targA) and \SIIHa\ ($+0.5$ for \targB\ and \targD) line ratios would suggest LINER ionization. While such emission can arise from shock excitation, other mechanisms including AGN photoionization and mixed AGN/stellar ionization can produce similar line ratios \citep[e.g.][]{Dopita1995}. Distinguishing between these mechanisms requires additional constraints. For example, \cite{Vayner2025} showed that shocked gas is associated with low-ionization line diagnostics (\OIHa\ and \SIIHa) and high velocity dispersion, together with the presence of a powerful nuclear outflow capable of driving the shocks. However, given the tentative nature of the \OI\ and \SII\ detections in our quasars, the line ratios alone cannot robustly distinguish between the possible ionization mechanisms. Moreover, they do not show broadened and/or asymmetric emission line profiles (even in \targD), so the presence of shock-driven feedback remains uncertain. While powerful quasar outflows may be unlikely, we cannot rule out stellar winds from the star-forming regions or even faint and unresolved, compact nuclear outflows that may disturb the host environment. 

Could the apparent lack of strong feedback be related to the young quasar lifetimes? One hypothesis is that the lifetime of young quasars is too short for quasar-driven outflows to develop across the interstellar medium. Galaxy-scale outflows driven by nuclear winds propagate on characteristic timescales $t_{dyn}\sim R_{out}/v_{out}$ \citep[e.g.][]{KingPounds2015,Harrison2018}. For an outflow traveling at $v_{out}\sim1000\rm~km~s^{-1}$ \citep[e.g.][]{LiuW2026}, reaching $R_{out}\sim5\rm~kpc$ corresponds to $t_{dyn}\sim5\rm~Myr$, which is longer than the inferred lifetimes ($t_Q\sim10^{2}$--$10^{5}\rm~yr$; \citealt{Durovcikova2025c}) of the young quasars in our sample. The predominantly star-forming ionization observed in these systems may indicate that the gas in the host galaxy has not been affected by the quasar feedback. If the apparent lack of feedback were primarily a consequence of the short quasar lifetimes, quasars with longer lifetimes (such as \targB) might be expected to show stronger signatures of feedback. Yet, we do not observe any obvious outflows in \targB. Cosmological simulations predict that luminous quasars ($L_{\rm bol}\gtrsim10^{47}\rm~erg~s^{-1}$) can drive large-scale outflows in typical $z\sim6$ quasar hosts \citep[e.g.,][]{Costa2018,Costa2022}. However, the potentially large \Mstar\ inferred for \targB\ may indicate a deeper gravitational potential, requiring a more powerful quasar to drive large-scale outflows. Thus, the absence of outflows in our sample may reflect a combination of factors, rather than lifetime alone. A statistical study with a larger sample of $z\sim6$ quasars spanning a range of lifetimes may be necessary to determine any links between the quasar lifetime, presence of outflows, and feedback.

\subsection{SMBH scaling relation}
The apparent lack of strong feedback can be considered in the context of the relative growth of the SMBHs and their host galaxies. The different locations on the \BHstar\ plane may reflect differences in the growth histories of the SMBHs and host galaxies \citep[see][for review]{FanX2023}. We examine the \BHstar\ relation for the three quasars in our sample. We obtain \Mbh\ from \cite{Durovcikova2025c} and compare them with the MZR-derived \Mstar\ values \citep{Faisst2026} for \targB, \targA, and \targD, as shown in Figure \ref{fig:BHscaling}. We compare our quasars against the local \cite{KormendyHo2013} and \cite{Reines2015} scaling relations and known quasar measurements at $z\sim5-6$ from literature. The \Mstar\ values from literature were mostly derived by decomposing the quasar-host emission in broadband imaging and fitting the spectral energy distributions \citep{Stone2024,Marshall2024,DingX2025,RenW2025}, which includes \targE\ \citep{YueM2024b} in our sample.

The three quasars do not appear to show any uniform offset from the local relation. One appears to have an overmassive SMBH (\targD), consistent with most high redshift quasars, and two (\targB\ and \targA) appear to be consistent with the \cite{Reines2015} relation and below the \cite{KormendyHo2013}-relation. Interestingly, \targD\ with significant quasar photoionization is the only target in our sample that lies above the local \BHstar\ relation, while the other two are associated with significant star-forming activity. One interpretation is that the stellar mass growth in \targB\ and \targA\ may be enabled by the lack of quasar feedback, as discussed earlier, while the galaxy growth in \targD\ may be suppressed by the quasar photoionization, despite the lack of outflows. However, the caveat to the interpretation of Figure \ref{fig:BHscaling} is that the MZR-inferred stellar masses are likely poorly constrained due to significant uncertainties in the \NIIHa\ line ratio (metallicity) measurements.

\begin{figure}
    \begin{center} 
    \begin{tabular}{cc}
   \includegraphics[width=\columnwidth]{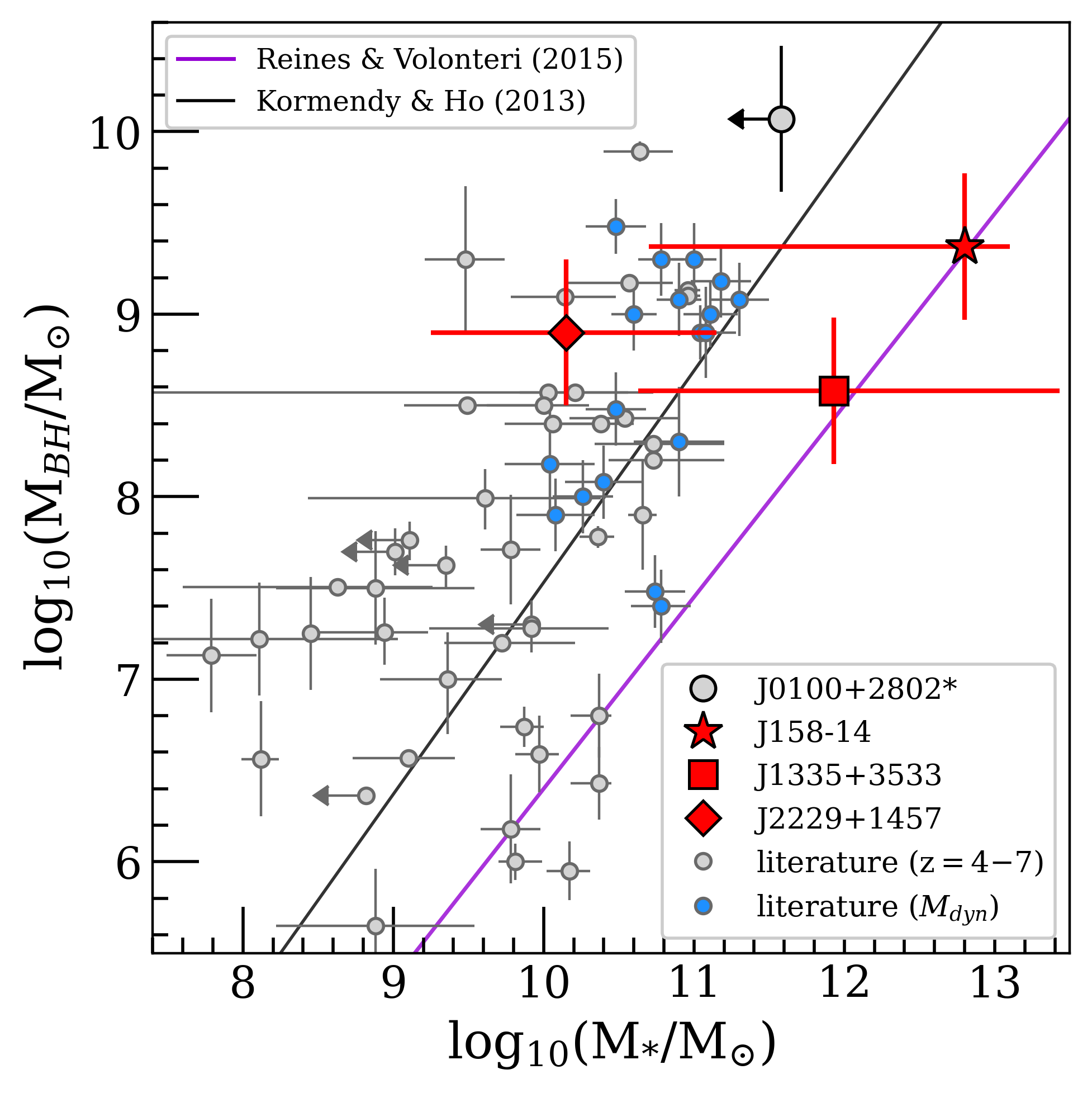}
    \end{tabular}
     \end{center}
    \caption{We show the \BHstar\ relation for \targA, \targB, and \targD\ (in red), using \Mbh\ derived by \cite{Durovcikova2025c} and \Mstar\ derived using the \cite{Faisst2026} MZR relation. We compare these values with the  local scaling relations \citep[in solid black and purple, ][]{KormendyHo2013,Reines2015} and measurements from literature at $z\sim5-6$ (in grey circles), in which \Mstar\ is derived from imaging \citep{Stone2024,Marshall2024,DingX2025,RenW2025}, including \targE\ \citep{YueM2024b}.}
    \label{fig:BHscaling}
\end{figure}

\subsection{Rotation in PSO J158-14}\label{sec-discuss-rotate}
\targB\ was identified as a ``young'' quasar based on its small proximity zone ($R_p\sim2$ pMpc; \citealt{Eilers2020}). However, a foreground metal-poor \Lya-absorber at $\sim29$ kpc likely truncates its proximity zone, suggesting that its inferred quasar lifetime is likely underestimated \citep{Durovcikova2025b}. Together with the detection of extended ionized \Lya\ emission with MUSE \citep{Durovcikova2025a,Durovcikova2025b} and extended \Ha\ and \OIII\ emission with JWST, nearly filling the NIRSpec FOV, \targB\ is consistent with an ``older'' quasar \citep[as discussed in][]{Durovcikova2025c}. 

The gas kinematics and ionization around \targB\ are intriguing. As discussed in Section \ref{sec-results}, we detect a velocity gradient within this extended structure along the east-west direction from $-400\rm~km~s^{-1}$ to $+400\rm~km~s^{-1}$, which could represent rotation, tidal flows, or biconical outflows. As discussed in Section \ref{sec-results-ionize}, the line ratio diagnostics (Figure \ref{fig:BPT-j158}) favor star formation as the main source of ionization. However, there are ambiguities with the weakly detected \OIII\ and \NII\ lines, so we cannot completely rule out a contribution of quasar ionization. Despite this caveat, both the line ratios and low velocity dispersion argue against fast-moving, biconical outflows. 

Another plausible interpretation is that of a rotating host galaxy. We measure $\Delta v/\sigma$ to quantify the degree of rotation support compared to random motions. The regions showing the velocity gradient have $\Delta v/\sigma\sim1$, suggesting moderate rotation, but largely turbulent dynamics. If we assume that the major kinematic axis runs along the major velocity gradient, we estimate the order-of-magnitude dynamical mass to be $M_{\rm dyn}\sim 10^{11}~M_{\astrosun}$, which is roughly consistent with the MZR-inferred \Mstar\ value, which may support the rotation interpretation.

Also, existing archival ALMA observations (2019.1.00111.S) reveal a bright, yet compact \CIIlambda\ with a smooth velocity gradient (Figure \ref{fig:alma-j158}). For both the ALMA and JWST velocity fields, we estimate the projected rotation axis from the boundary separating the predominantly blueshifted and redshifted regions. We then compare their velocity axes and find that the two gas phases have a projected offset of $\phi\approx50^{\circ}-60^{\circ}$, with the caveat that the recovered ionized velocity map is patchy and thus the rotation axis is not very well determined.

\begin{figure}
    \begin{center} 
    \begin{tabular}{cc}
   \includegraphics[width=0.9\columnwidth]{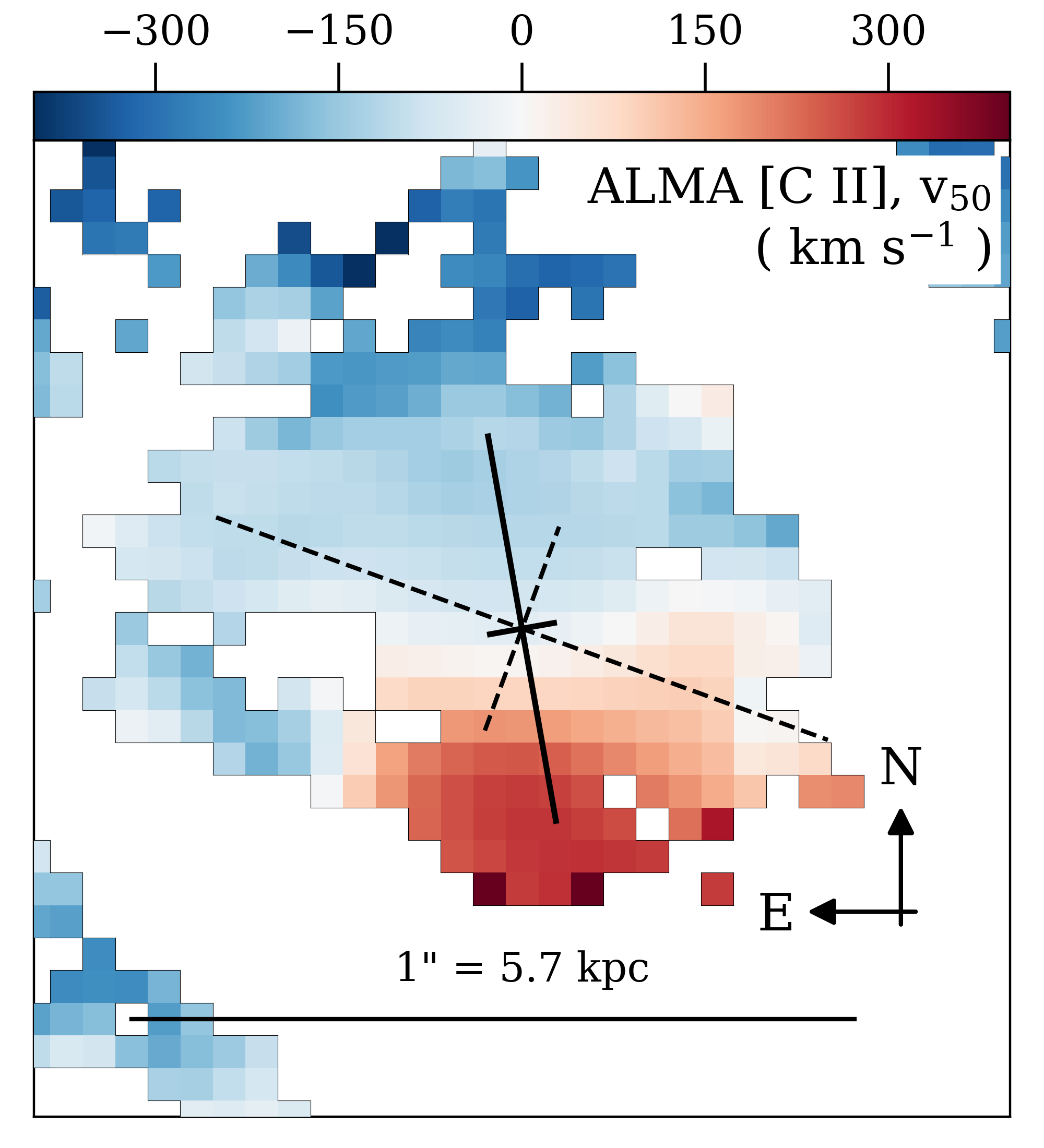}
    \end{tabular}
     \end{center}
    \caption{We show the ALMA observation of \targB\ and the corresponding \CII\ velocity map. We compare the LOS velocity axes. The cold gas axis is indicated with solid black line, and the ionized gas axis with a dashed black line, which is misaligned by $\phi\approx50-60^{\circ}$.}
    \label{fig:alma-j158}
\end{figure}

Simulations predict that galaxies form through chaotic and turbulent processes in the early universe involving rapid inflows, merger activity, and feedback that stir the gas at all scales. Ordered rotation is typically a signpost of a dynamically settled galaxy environment, which has been detected in quasar hosts and galaxies at $z>6$, traced with the cold molecular phase \cite[e.g.][]{Smit2018,Venemans2020}. While the velocity fields for J158-14 observed with JWST and ALMA (Figures \ref{fig:map-j158} and \ref{fig:alma-j158}) resemble rotating gas, it is unlikely that they represent a coherent, multi-phase rotating structure, based on the misalignment in the velocity fields. We estimate the dynamical timescale of the observed gas $r=5\rm~kpc$ to be $t_{\rm dyn}\sim r/v_{50} \sim10\rm~Myr$, with a factor-of-few uncertainty due to the unknown inclination angle, in which the settling timescale for gas rotation is typically on order $10\times-100\times$ the dynamical timescale. Assuming that the observed gas traces ordered rotation, it would suggest that \targB\ has not experienced a major merger for at least $100\rm~Myr$. 

\subsection{Faint emission around J0100+2802}\label{sec-discuss-companion}
\targE\ is one of the most luminous quasars known at $z>6$, hosting a massive $\sim10^{10}M_{\astrosun}$ SMBH \citep{WuXB2015}. The detection of ionized gas around \targE\ is primarily limited by the bright quasar PSF. In contrast, \cite{Durovcikova2025c} detects emission closer to the quasar, although with the tradeoff of lacking spaxel-by-spaxel line fits. The bright PSF also makes it difficult to detect the host galaxy in deep NIRCam imaging observations (shown in \citealt{Eilers2023}). However, we have a possible detection of two redshifted gas clumps or candidate companions - one to the north ($r\sim1.3''$, 7.2 kpc) and another to the west ($r\sim1.5''$, 8.3 kpc), as shown in Figure \ref{fig:map-j0100}. However, without the detection of a stellar continuum, the line ratio diagnostics alone do not establish these spatially and kinematically distinct, emission line structures as companion galaxies \citep[see][]{WangW2025}. 

We briefly compare this detection with previous studies of \targE. {Previous NIRCam wide-field slitless spectroscopy revealed a significant overdensity of [OIII]-emitting galaxies around \targE, identifying 24 galaxies within $\pm1000\rm~km~s^{-1}$ of the quasar and a galaxy overdensity of $\delta_{gal}=29\pm10$ within 2 cMpc} \citep{Kashino2023,Eilers2024}. Despite this, the close NIRSpec line-emitters identified in this study were not detected with NIRCam \citep{Eilers2023}, because the quasar PSF dominates the observed flux, possibly hinting at the faint nature of the host and companions. Previous ALMA observations of the far-infrared continuum, CO, and [CII] emission also reveal companions around \targE\ \citep{WangF2019b,Venemans2020,Tripodi2024}. Interestingly, \cite{Tripodi2024} reveal a [CII]-bright, star-forming region/companion that extends westward out to $5''$ with a redshift of up to $+240\rm~km~s^{-1}$. This redshifted [CII] structure overlaps with our detection of the \Ha- and \OIII-emitting region to the west of \targE. We overplot contours from the archival ALMA [CII] observation (2021.1.00211.S) against our NIRSpec data in Figure \ref{fig:map-j0100}. 

The relatively short lifetime estimates of \targE\ ($t_{\rm Q}\lesssim10^5\rm~yr$; \citealt{Durovcikova2025a}) imply that its nuclear activity has been triggered recently. While we cannot definitively link the possible merger activity to the quasar activity, the detection of multiple companions offers one of the first glimpses of a young quasar embedded in a dynamically rich environment. 

\section{Summary and Conclusion} \label{sec-concl}
We have presented $\rm\sim19~hours$ of JWST/NIRSpec IFU observations of the rest-frame optical emission of five quasars at $z\sim6$  with small proximity zones. Using \qdfit, we performed spatially-resolved, spectral decomposition of the quasar continuum and the narrow optical emission lines to subtract the bright quasar PSF and detect the diffuse ionized gas emission associated with the host galaxies. We have detected \Ha, \Hb, \NII$\lambda\lambda 6548,6583$, \OIII$\lambda\lambda 4959,5007$, \SII$\lambda\lambda 6716,6731$, and \OI$\lambda6300$. 

We generate moment maps -- integrated intensity, velocity dispersion, and velocity shifts of \Ha\ and \OIII\ emission lines. Four of the five quasars show spatially extended emission, whereas one source remains only marginally detected. As discussed in \citet{Durovcikova2025c} the spatial extents of the nebulae confirm the short lifetimes measured from their rest-UV measurements \citep{Durovcikova2025a} as well as from proximity zones, with the exception of \targB.

Using the \OIIIHb, \NIIHa, \SIIHa, and \OIHa\ line ratio diagnostics (BPT and VO87), we examine the ionization mechanisms of the extended gas. Three quasars in the sample show low \OIIIHb, which suggests ionization in the host environment is primarily dominated by star formation rather than by quasar photoionization. \targD\ is the only target with a prominent contribution from quasar photoionization. By selecting spaxels associated with star formation and integrating the \Ha\ flux, we estimate the SFR values around $\sim~300~M_{\astrosun}\rm~yr^{-1}$. \targB\ appears to have an exceptionally high SFR of $\sim 4000~M_{\astrosun}\rm~yr^{-1}$. Nonetheless, the \Ha-based SFR values are consistent with the far-infrared SFR estimates. The oxygen-abundance measurements of $\rm 12+\log(O/H)\sim8.6\pm0.3$ suggest moderately enriched environments. \Mstar\ inferred from MZR suggest that some quasars may be broadly consistent with the local \BHstar\ scaling relation, although with substantial uncertainties, indicating diverse SMBH–host galaxy growth histories in our sample.

Based on the narrow emission line kinematics, there is little evidence for fast-moving outflows in any of these targets. Instead, the gas dynamics appear to trace dispersion-dominated turbulence, mergers, and even rotation: \targD\ has a turbulent velocity structure, while \targE\ has two neighboring companions, and \targB\ has a velocity gradient that suggests the presence of rotating gas. If the interpretation of \targB\ is correct, this would suggest the first detection of an extended, rotating, ionized gas in a quasar host at this epoch. 

Although the gas kinematics in each quasar vary, these quasars consistently have slow-moving gas, predominantly ionized by star formation. One possible interpretation is that the lifetime of young quasars is too short to sufficiently ionize the surrounding environment. As a result, quasar feedback in this early phase of growth may be limited, allowing star formation to dominate the observed ionization of the environment. 

\begin{acknowledgments}
This work is based on observations made with the NASA/ESA/CSA James Webb Space Telescope. The data were obtained from the Mikulski Archive for Space Telescopes at the Space Telescope Science Institute, which is operated by the Association of Universities for Research in Astronomy, Inc., under NASA contract NAS 5-03127 for JWST. These observations are associated with programs \#\progNum\ and \#\progGTO. All of the JWST data presented in this article were obtained from the Mikulski Archive for Space Telescopes (MAST) at the Space Telescope Science Institute. The specific observations analyzed can be accessed via \dataset[MASTDOI]{https://doi.org/10.17909/zq7z-r391}.

Support for program \#\progNum\ was provided by NASA through a grant from the Space Telescope Science Institute, which is operated by the Association of Universities for Research in Astronomy, Inc., under NASA contract NAS 5-03127.

{The National Radio Astronomy Observatory and Green Bank Observatory are facilities of the U.S. National Science Foundation operated under cooperative agreement by Associated Universities, Inc. This paper makes use of the following ALMA data: ADS/JAO.ALM\#2019.1.00111.S. ALMA is a partnership of ESO (representing its member states), NSF (USA) and NINS (Japan), together with NRC (Canada), NSTC and ASIAA (Taiwan), and KASI (Republic of Korea), in cooperation with the Republic of Chile. The Joint ALMA Observatory is operated by ESO, AUI/NRAO and NAOJ. The ALMA data are publicly available through the \dataset[ALMA Science Archive]{https://almascience.nrao.edu/alma-data/archive}.}

This research was supported by the Munich Institute for Astro-, Particle and BioPhysics (MIAPbP), which is funded by the Deutsche Forschungsgemeinschaft (DFG, German Research Foundation) under Germany´s Excellence Strategy – EXC-2094 – 390783311. Y.I. thanks the MIAPbP workshop participants for fruitful discussions.

Y.I. acknowledges the MIT Office of Research Computing and Data for providing high performance computing resources that have contributed to the research results reported within this paper. 

R.B. is supported by the SNSF through the Ambizione Grant PZ00P2\_223532. 

The authors thank the anonymous referee for their helpful suggestions.
\end{acknowledgments}

%

\vspace{5mm}
\facilities{JWST, ALMA}


\software{\texttt{astropy} \citep{astropy2013,astropy2018,astropy2022}, \texttt{Photutils} \citep{photutils2024}, \qdfit\ \citep{q3dfit2023}
}

\newpage

\bibliography{zBIB}{}

@article{astropy2013,
    author = {{Astropy Collaboration} and {Robitaille}, Thomas P. and {Tollerud}, Erik J. and {Greenfield}, Perry and {Droettboom}, Michael and {Bray}, Erik and {Aldcroft}, Tom and {Davis}, Matt and {Ginsburg}, Adam and {Price-Whelan}, Adrian M. and {Kerzendorf}, Wolfgang E. and {Conley}, Alexander and {Crighton}, Neil and {Barbary}, Kyle and {Muna}, Demitri and {Ferguson}, Henry and {Grollier}, Fr{\'e}d{\'e}ric and {Parikh}, Madhura M. and {Nair}, Prasanth H. and {Unther}, Hans M. and {Deil}, Christoph and {Woillez}, Julien and {Conseil}, Simon and {Kramer}, Roban and {Turner}, James E.~H. and {Singer}, Leo and {Fox}, Ryan and {Weaver}, Benjamin A. and {Zabalza}, Victor and {Edwards}, Zachary I. and {Azalee Bostroem}, K. and {Burke}, D.~J. and {Casey}, Andrew R. and {Crawford}, Steven M. and {Dencheva}, Nadia and {Ely}, Justin and {Jenness}, Tim and {Labrie}, Kathleen and {Lim}, Pey Lian and {Pierfederici}, Francesco and {Pontzen}, Andrew and {Ptak}, Andy and {Refsdal}, Brian and {Servillat}, Mathieu and {Streicher}, Ole},
            title = "{Astropy: A community Python package for astronomy}",
          journal = {\aap},
             year = 2013,
            month = oct,
           volume = {558},
              eid = {A33},
            pages = {A33},
              doi = {10.1051/0004-6361/201322068},
    archivePrefix = {arXiv},
           eprint = {1307.6212},
     primaryClass = {astro-ph.IM},
           adsurl = {https://ui.adsabs.harvard.edu/abs/2013A&A...558A..33A}
}

@ARTICLE{astropy2018,
       author = {{Astropy Collaboration} and {Price-Whelan}, A.~M. and {Sip{\H{o}}cz}, B.~M. and {G{\"u}nther}, H.~M. and {Lim}, P.~L. and {Crawford}, S.~M. and {Conseil}, S. and {Shupe}, D.~L. and {Craig}, M.~W. and {Dencheva}, N. and {Ginsburg}, A. and {VanderPlas}, J.~T. and {Bradley}, L.~D. and {P{\'e}rez-Su{\'a}rez}, D. and {de Val-Borro}, M. and {Aldcroft}, T.~L. and {Cruz}, K.~L. and {Robitaille}, T.~P. and {Tollerud}, E.~J. and {Ardelean}, C. and {Babej}, T. and {Bach}, Y.~P. and {Bachetti}, M. and {Bakanov}, A.~V. and {Bamford}, S.~P. and {Barentsen}, G. and {Barmby}, P. and {Baumbach}, A. and {Berry}, K.~L. and {Biscani}, F. and {Boquien}, M. and {Bostroem}, K.~A. and {Bouma}, L.~G. and {Brammer}, G.~B. and {Bray}, E.~M. and {Breytenbach}, H. and {Buddelmeijer}, H. and {Burke}, D.~J. and {Calderone}, G. and {Cano Rodr{\'\i}guez}, J.~L. and {Cara}, M. and {Cardoso}, J.~V.~M. and {Cheedella}, S. and {Copin}, Y. and {Corrales}, L. and {Crichton}, D. and {D'Avella}, D. and {Deil}, C. and {Depagne}, {\'E}. and {Dietrich}, J.~P. and {Donath}, A. and {Droettboom}, M. and {Earl}, N. and {Erben}, T. and {Fabbro}, S. and {Ferreira}, L.~A. and {Finethy}, T. and {Fox}, R.~T. and {Garrison}, L.~H. and {Gibbons}, S.~L.~J. and {Goldstein}, D.~A. and {Gommers}, R. and {Greco}, J.~P. and {Greenfield}, P. and {Groener}, A.~M. and {Grollier}, F. and {Hagen}, A. and {Hirst}, P. and {Homeier}, D. and {Horton}, A.~J. and {Hosseinzadeh}, G. and {Hu}, L. and {Hunkeler}, J.~S. and {Ivezi{\'c}}, {\v{Z}}. and {Jain}, A. and {Jenness}, T. and {Kanarek}, G. and {Kendrew}, S. and {Kern}, N.~S. and {Kerzendorf}, W.~E. and {Khvalko}, A. and {King}, J. and {Kirkby}, D. and {Kulkarni}, A.~M. and {Kumar}, A. and {Lee}, A. and {Lenz}, D. and {Littlefair}, S.~P. and {Ma}, Z. and {Macleod}, D.~M. and {Mastropietro}, M. and {McCully}, C. and {Montagnac}, S. and {Morris}, B.~M. and {Mueller}, M. and {Mumford}, S.~J. and {Muna}, D. and {Murphy}, N.~A. and {Nelson}, S. and {Nguyen}, G.~H. and {Ninan}, J.~P. and {N{\"o}the}, M. and {Ogaz}, S. and {Oh}, S. and {Parejko}, J.~K. and {Parley}, N. and {Pascual}, S. and {Patil}, R. and {Patil}, A.~A. and {Plunkett}, A.~L. and {Prochaska}, J.~X. and {Rastogi}, T. and {Reddy Janga}, V. and {Sabater}, J. and {Sakurikar}, P. and {Seifert}, M. and {Sherbert}, L.~E. and {Sherwood-Taylor}, H. and {Shih}, A.~Y. and {Sick}, J. and {Silbiger}, M.~T. and {Singanamalla}, S. and {Singer}, L.~P. and {Sladen}, P.~H. and {Sooley}, K.~A. and {Sornarajah}, S. and {Streicher}, O. and {Teuben}, P. and {Thomas}, S.~W. and {Tremblay}, G.~R. and {Turner}, J.~E.~H. and {Terr{\'o}n}, V. and {van Kerkwijk}, M.~H. and {de la Vega}, A. and {Watkins}, L.~L. and {Weaver}, B.~A. and {Whitmore}, J.~B. and {Woillez}, J. and {Zabalza}, V. and {Astropy Contributors}},
        title = "{The Astropy Project: Building an Open-science Project and Status of the v2.0 Core Package}",
      journal = {\aj},
         year = 2018,
        month = sep,
       volume = {156},
       number = {3},
          eid = {123},
        pages = {123},
          doi = {10.3847/1538-3881/aabc4f},
archivePrefix = {arXiv},
       eprint = {1801.02634},
 primaryClass = {astro-ph.IM},
       adsurl = {https://ui.adsabs.harvard.edu/abs/2018AJ....156..123A}
}

@article{astropy2022,
       author = {{Astropy Collaboration} and {Price-Whelan}, Adrian M. and {Lim}, Pey Lian and {Earl}, Nicholas and {Starkman}, Nathaniel and {Bradley}, Larry and {Shupe}, David L. and {Patil}, Aarya A. and {Corrales}, Lia and {Brasseur}, C.~E. and {N{\"o}the}, Maximilian and {Donath}, Axel and {Tollerud}, Erik and {Morris}, Brett M. and {Ginsburg}, Adam and {Vaher}, Eero and {Weaver}, Benjamin A. and {Tocknell}, James and {Jamieson}, William and {van Kerkwijk}, Marten H. and {Robitaille}, Thomas P. and {Merry}, Bruce and {Bachetti}, Matteo and {G{\"u}nther}, H. Moritz and {Aldcroft}, Thomas L. and {Alvarado-Montes}, Jaime A. and {Archibald}, Anne M. and {B{\'o}di}, Attila and {Bapat}, Shreyas and {Barentsen}, Geert and {Baz{\'a}n}, Juanjo and {Biswas}, Manish and {Boquien}, M{\'e}d{\'e}ric and {Burke}, D.~J. and {Cara}, Daria and {Cara}, Mihai and {Conroy}, Kyle E. and {Conseil}, Simon and {Craig}, Matthew W. and {Cross}, Robert M. and {Cruz}, Kelle L. and {D'Eugenio}, Francesco and {Dencheva}, Nadia and {Devillepoix}, Hadrien A.~R. and {Dietrich}, J{\"o}rg P. and {Eigenbrot}, Arthur Davis and {Erben}, Thomas and {Ferreira}, Leonardo and {Foreman-Mackey}, Daniel and {Fox}, Ryan and {Freij}, Nabil and {Garg}, Suyog and {Geda}, Robel and {Glattly}, Lauren and {Gondhalekar}, Yash and {Gordon}, Karl D. and {Grant}, David and {Greenfield}, Perry and {Groener}, Austen M. and {Guest}, Steve and {Gurovich}, Sebastian and {Handberg}, Rasmus and {Hart}, Akeem and {Hatfield-Dodds}, Zac and {Homeier}, Derek and {Hosseinzadeh}, Griffin and {Jenness}, Tim and {Jones}, Craig K. and {Joseph}, Prajwel and {Kalmbach}, J. Bryce and {Karamehmetoglu}, Emir and {Ka{\l}uszy{\'n}ski}, Miko{\l}aj and {Kelley}, Michael S.~P. and {Kern}, Nicholas and {Kerzendorf}, Wolfgang E. and {Koch}, Eric W. and {Kulumani}, Shankar and {Lee}, Antony and {Ly}, Chun and {Ma}, Zhiyuan and {MacBride}, Conor and {Maljaars}, Jakob M. and {Muna}, Demitri and {Murphy}, N.~A. and {Norman}, Henrik and {O'Steen}, Richard and {Oman}, Kyle A. and {Pacifici}, Camilla and {Pascual}, Sergio and {Pascual-Granado}, J. and {Patil}, Rohit R. and {Perren}, Gabriel I. and {Pickering}, Timothy E. and {Rastogi}, Tanuj and {Roulston}, Benjamin R. and {Ryan}, Daniel F. and {Rykoff}, Eli S. and {Sabater}, Jose and {Sakurikar}, Parikshit and {Salgado}, Jes{\'u}s and {Sanghi}, Aniket and {Saunders}, Nicholas and {Savchenko}, Volodymyr and {Schwardt}, Ludwig and {Seifert-Eckert}, Michael and {Shih}, Albert Y. and {Jain}, Anany Shrey and {Shukla}, Gyanendra and {Sick}, Jonathan and {Simpson}, Chris and {Singanamalla}, Sudheesh and {Singer}, Leo P. and {Singhal}, Jaladh and {Sinha}, Manodeep and {Sip{\H{o}}cz}, Brigitta M. and {Spitler}, Lee R. and {Stansby}, David and {Streicher}, Ole and {{\v{S}}umak}, Jani and {Swinbank}, John D. and {Taranu}, Dan S. and {Tewary}, Nikita and {Tremblay}, Grant R. and {de Val-Borro}, Miguel and {Van Kooten}, Samuel J. and {Vasovi{\'c}}, Zlatan and {Verma}, Shresth and {de Miranda Cardoso}, Jos{\'e} Vin{\'\i}cius and {Williams}, Peter K.~G. and {Wilson}, Tom J. and {Winkel}, Benjamin and {Wood-Vasey}, W.~M. and {Xue}, Rui and {Yoachim}, Peter and {Zhang}, Chen and {Zonca}, Andrea and {Astropy Project Contributors}},
        title = "{The Astropy Project: Sustaining and Growing a Community-oriented Open-source Project and the Latest Major Release (v5.0) of the Core Package}",
      journal = {\apj},
         year = 2022,
        month = aug,
       volume = {935},
       number = {2},
          eid = {167},
        pages = {167},
          doi = {10.3847/1538-4357/ac7c74},
archivePrefix = {arXiv},
       eprint = {2206.14220},
 primaryClass = {astro-ph.IM},
       adsurl = {https://ui.adsabs.harvard.edu/abs/2022ApJ...935..167A}
}

@article{Baldwin1981,
 author = {{Baldwin}, J. A. and {Phillips}, M. M. and {Terlevich}, R. },
 doi = {10.1086/130766},
 issn = {0004-6280},
 journal = {\pasp},
 month = {2},
 pages = {5},
 title = {Classification parameters for the emission-line spectra of extragalactic objects},
 url = {http://iopscience.iop.org/article/10.1086/130766},
 volume = {93},
 year = {1981}
}

@article{Banados2018a,
  author = {{Ba{\~n}ados}, Eduardo and {Venemans}, Bram P. and {Mazzucchelli}, Chiara and {Farina}, Emanuele P. and {Walter}, Fabian and {Wang}, Feige and {Decarli}, Roberto and {Stern}, Daniel and {Fan}, Xiaohui and {Davies}, Frederick B. and {Hennawi}, Joseph F. and {Simcoe}, Robert A. and {Turner}, Monica L. and {Rix}, Hans-Walter and {Yang}, Jinyi and {Kelson}, Daniel D. and {Rudie}, Gwen C. and {Winters}, Jan Martin},
        title = "{An 800-million-solar-mass black hole in a significantly neutral Universe at a redshift of 7.5}",
      journal = {\nat},
         year = 2018,
        month = jan,
       volume = {553},
       number = {7689},
        pages = {473-476},
          doi = {10.1038/nature25180},
archivePrefix = {arXiv},
       eprint = {1712.01860},
 primaryClass = {astro-ph.GA},
       adsurl = {https://ui.adsabs.harvard.edu/abs/2018Natur.553..473B}
}

@ARTICLE{Bentz2025,
       author = {{Bentz}, Misty C.},
        title = "{The NIRSpec IFU Point Spread Function}",
      journal = {Research Notes of the American Astronomical Society},
         year = 2025,
        month = may,
       volume = {9},
       number = {5},
          eid = {128},
        pages = {128},
          doi = {10.3847/2515-5172/adddac},
       adsurl = {https://ui.adsabs.harvard.edu/abs/2025RNAAS...9..128B}
}

@article{Boker2022,
 author = {{Böker}, T.  and {Arribas}, S.  and {Lützgendorf}, N.  and {Oliveira}, C. A. d. and {Beck}, T. L. and {Birkmann}, S.  and {Bunker}, A. J. and {Charlot}, S.  and {Marchi}, G. d. and {Ferruit}, P.  and {Giardino}, G.  and {Jakobsen}, P.  and {Kumari}, N.  and {López-Caniego}, M.  and {Maiolino}, R.  and {Manjavacas}, E.  and {Marston}, A.  and {Moseley}, S. H. and {Muzerolle}, J.  and {Ogle}, P.  and {Pirzkal}, N.  and {Rauscher}, B.  and {Rawle}, T.  and {Rix}, H.-W.   and {Sabbi}, E.  and {Sargent}, B.  and {Sirianni}, M.  and {Plate}, M. t. and {Valenti}, J.  and {Willott}, C. J. and {Zeidler}, P. },
 doi = {10.1051/0004-6361/202142589},
 issn = {0004-6361},
 journal = {\aap},
 month = {5},
 pages = {A82},
 title = {The Near-Infrared Spectrograph (NIRSpec) on the James Webb Space Telescope},
 url = {https://www.aanda.org/10.1051/0004-6361/202142589},
 volume = {661},
 year = {2022}
}

@ARTICLE{Burgarella2025,
       author = {{Burgarella}, Denis and {Buat}, V{\'e}ronique and {Theul{\'e}}, Patrice and {Zavala}, Jorge and {Dickinson}, Mark and {Arrabal Haro}, Pablo and {Bagley}, Micaela B. and {Boquien}, M{\'e}d{\'e}ric and {Cleri}, Nikko and {Dewachter}, Tim and {Ferguson}, Henry C. and {Fern{\`a}ndez}, Vital and {Finkelstein}, Steven L. and {Gawiser}, Eric and {Grazian}, Andrea and {Grogin}, Norman and {Holwerda}, Benne W. and {Kartaltepe}, Jeyhan S. and {Kewley}, Lisa and {Kirkpatrick}, Allison and {Kocevski}, Dale and {Koekemoer}, Anton M. and {Long}, Arianna and {Lotz}, Jennifer and {Lucas}, Ray A. and {Mobasher}, Bahram and {Papovich}, Casey and {P{\'e}rez-Gonz{\`a}lez}, Pablo G. and {Pirzkal}, Nor and {Ravindranath}, Swara and {Rodighiero}, Giulia and {Roehlly}, Yannick and {Rose}, Caitlin and {Seill{\'e}}, Lise-Marie and {Somerville}, Rachel and {Wilkins}, Steve and {Yang}, Guang and {Yung}, L.~Y. Aaron},
        title = "{CEERS: Possibly forging the first dust grains in the universe: A population of galaxies with spectroscopically derived extremely low dust attenuation (GELDA) at 4.0 < z {\ensuremath{\lesssim}} 11.4}",
      journal = {\aap},
         year = 2025,
        month = jul,
       volume = {699},
          eid = {A336},
        pages = {A336},
          doi = {10.1051/0004-6361/202554231},
archivePrefix = {arXiv},
       eprint = {2504.13118},
 primaryClass = {astro-ph.GA},
       adsurl = {https://ui.adsabs.harvard.edu/abs/2025A&A...699A.336B}
}

@ARTICLE{ChenYC2025,
       author = {{Chen}, Yu-Ching and {Zakamska}, Nadia L. and {Vayner}, Andrey and {Neustadt}, Jack M.~M. and {Wylezalek}, Dominika and {Rupke}, David S.~N. and {Veilleux}, Sylvain and {Bertemes}, Caroline and {Ishikawa}, Yuzo and {Lau}, Marie Wingyee and {Liu}, Weizhe and {Perrin}, Marshall D.},
        title = "{JWST Integral Field Unit Observations Uncover Host Galaxy Continua in Extremely Red and Obscured Quasars}",
      journal = {\apj},
         year = 2026,
        month = jul,
       volume = {1006},
       number = {1},
          eid = {76},
        pages = {76},
          doi = {10.3847/1538-4357/ae7c01},
archivePrefix = {arXiv},
       eprint = {2506.12124},
 primaryClass = {astro-ph.GA},
       adsurl = {https://ui.adsabs.harvard.edu/abs/2026ApJ..1006...76C}
}

@ARTICLE{Costa2018,
       author = {{Costa}, Tiago and {Rosdahl}, Joakim and {Sijacki}, Debora and {Haehnelt}, Martin G.},
        title = "{Driving gas shells with radiation pressure on dust in radiation-hydrodynamic simulations}",
      journal = {\mnras},
         year = 2018,
        month = jan,
       volume = {473},
       number = {3},
        pages = {4197-4219},
          doi = {10.1093/mnras/stx2598},
archivePrefix = {arXiv},
       eprint = {1703.05766},
 primaryClass = {astro-ph.GA},
       adsurl = {https://ui.adsabs.harvard.edu/abs/2018MNRAS.473.4197C}
}

@ARTICLE{Costa2022,
       author = {{Costa}, Tiago and {Arrigoni Battaia}, Fabrizio and {Farina}, Emanuele P. and {Keating}, Laura C. and {Rosdahl}, Joakim and {Kimm}, Taysun},
        title = "{AGN-driven outflows and the formation of Ly{\ensuremath{\alpha}} nebulae around high-z quasars}",
      journal = {\mnras},
         year = 2022,
        month = dec,
       volume = {517},
       number = {2},
        pages = {1767-1790},
          doi = {10.1093/mnras/stac2432},
archivePrefix = {arXiv},
       eprint = {2203.11232},
 primaryClass = {astro-ph.GA},
       adsurl = {https://ui.adsabs.harvard.edu/abs/2022MNRAS.517.1767C}
}

@ARTICLE{Davies2019,
       author = {{Davies}, Frederick B. and {Hennawi}, Joseph F. and {Eilers}, Anna-Christina},
        title = "{Evidence for Low Radiative Efficiency or Highly Obscured Growth of $z > 7$ Quasars}",
      journal = {\apjl},
         year = 2019,
        month = oct,
       volume = {884},
       number = {1},
          eid = {L19},
        pages = {L19},
          doi = {10.3847/2041-8213/ab42e3},
archivePrefix = {arXiv},
       eprint = {1906.10130},
 primaryClass = {astro-ph.GA},
       adsurl = {https://ui.adsabs.harvard.edu/abs/2019ApJ...884L..19D}
}

@ARTICLE{Davies2020,
       author = {{Davies}, Frederick B. and {Wang}, Feige and {Eilers}, Anna-Christina and {Hennawi}, Joseph F.},
        title = "{Constraining the Gravitational Lensing of z {\ensuremath{\gtrsim}} 6 Quasars from Their Proximity Zones}",
      journal = {\apjl},
         year = 2020,
        month = dec,
       volume = {904},
       number = {2},
          eid = {L32},
        pages = {L32},
          doi = {10.3847/2041-8213/abc61f},
archivePrefix = {arXiv},
       eprint = {2007.15657},
 primaryClass = {astro-ph.GA},
       adsurl = {https://ui.adsabs.harvard.edu/abs/2020ApJ...904L..32D}
}

@ARTICLE{Decarli2024,
       author = {{Decarli}, Roberto and {Loiacono}, Federica and {Farina}, Emanuele Paolo and {Dotti}, Massimo and {Lupi}, Alessandro and {Meyer}, Romain A. and {Mignoli}, Marco and {Pensabene}, Antonio and {Strauss}, Michael A. and {Venemans}, Bram and {Yang}, Jinyi and {Walter}, Fabian and {Wolf}, Julien and {Ba{\~n}ados}, Eduardo and {Blecha}, Laura and {Bosman}, Sarah and {Carilli}, Chris L. and {Comastri}, Andrea and {Connor}, Thomas and {Costa}, Tiago and {Eilers}, Anna-Christina and {Fan}, Xiaohui and {Gilli}, Roberto and {Jun}, Hyunsung D. and {Liu}, Weizhe and {Marshall}, Madeline A. and {Mazzucchelli}, Chiara and {Neeleman}, Marcel and {Onoue}, Masafusa and {Overzier}, Roderik and {Pudoka}, Maria Anne and {Riechers}, Dominik A. and {Rix}, Hans-Walter and {Schindler}, Jan-Torge and {Trakhtenbrot}, Benny and {Trebitsch}, Maxime and {Vestergaard}, Marianne and {Volonteri}, Marta and {Wang}, Feige and {Zhang}, Huanian and {Zou}, Siwei},
        title = "{A quasar-galaxy merger at z {\ensuremath{\sim}} 6.2: Rapid host growth via the accretion of two massive satellite galaxies}",
      journal = {\aap},
         year = 2024,
        month = sep,
       volume = {689},
          eid = {A219},
        pages = {A219},
          doi = {10.1051/0004-6361/202449239},
archivePrefix = {arXiv},
       eprint = {2406.06697},
 primaryClass = {astro-ph.GA},
       adsurl = {https://ui.adsabs.harvard.edu/abs/2024A&A...689A.219D}
}

@article{DingX2023,
 author = {{Ding}, X.  and {Onoue}, M.  and {Silverman}, J. D. and {Matsuoka}, Y.  and {Izumi}, T.  and {Strauss}, M. A. and {Jahnke}, K.  and {Phillips}, C. L. and {Li}, J.  and {Volonteri}, M.  and {Haiman}, Z.  and {Andika}, I. T. and {Aoki}, K.  and {Baba}, S.  and {Bieri}, R.  and {Bosman}, S. E. I. and {Bottrell}, C.  and {Eilers}, A.-C.   and {Fujimoto}, S.  and {Habouzit}, M.  and {Imanishi}, M.  and {Inayoshi}, K.  and {Iwasawa}, K.  and {Kashikawa}, N.  and {Kawaguchi}, T.  and {Kohno}, K.  and {Lee}, C.-H.   and {Lupi}, A.  and {Lyu}, J.  and {Nagao}, T.  and {Overzier}, R.  and {Schindler}, J.-T.   and {Schramm}, M.  and {Shimasaku}, K.  and {Toba}, Y.  and {Trakhtenbrot}, B.  and {Trebitsch}, M.  and {Treu}, T.  and {Umehata}, H.  and {Venemans}, B. P. and {Vestergaard}, M.  and {Walter}, F.  and {Wang}, F.  and {Yang}, J. },
 doi = {10.1038/s41586-023-06345-5},
 issn = {0028-0836},
 issue = {7977},
 journal = {Nature},
 month = {9},
 pages = {51-55},
 title = {Detection of stellar light from quasar host galaxies at redshifts above 6},
 volume = {621},
 year = {2023}
}

@ARTICLE{DingX2025,
       author = {{Ding}, Xuheng and {Onoue}, Masafusa and {Silverman}, John D. and {Matsuoka}, Yoshiki and {Izumi}, Takuma and {Strauss}, Michael A. and {Yang}, Lilan and {Jahnke}, Knud and {Phillips}, Camryn L. and {Treu}, Tommaso and {Andika}, Irham T. and {Aoki}, Kentaro and {Arita}, Junya and {Baba}, Shunsuke and {Bosman}, Sarah E.~I. and {Eilers}, Anna-Christina and {Fujimoto}, Seiji and {Haiman}, Zoltan and {Imanishi}, Masatoshi and {Inayoshi}, Kohei and {Iwasawa}, Kazushi and {Kartaltepe}, Jeyhan and {Kashikawa}, Nobunari and {Kawaguchi}, Toshihiro and {Li}, Junyao and {Lee}, Chien-Hsiu and {Lupi}, Alessandro and {Schindler}, Jan-Torge and {Schramm}, Malte and {Shimasaku}, Kazuhiro and {Shuntov}, Marko and {Tanaka}, Takumi S. and {Toba}, Yoshiki and {Vestergaard}, Marianne and {Wang}, Feige and {Yang}, Jinyi},
        title = "{SHELLQs-JWST Unveils the Host Galaxies of Twelve Quasars at $z>6$}",
      journal = {arXiv e-prints},
         year = 2025,
        month = may,
          eid = {arXiv:2505.03876},
        pages = {arXiv:2505.03876},
          doi = {10.48550/arXiv.2505.03876},
archivePrefix = {arXiv},
       eprint = {2505.03876},
 primaryClass = {astro-ph.GA},
       adsurl = {https://ui.adsabs.harvard.edu/abs/2025arXiv250503876D}
}

@ARTICLE{Dopita1995,
       author = {{Dopita}, Michael A. and {Sutherland}, Ralph S.},
        title = "{Spectral Signatures of Fast Shocks. II. Optical Diagnostic Diagrams}",
      journal = {\apj},
         year = 1995,
        month = dec,
       volume = {455},
        pages = {468},
          doi = {10.1086/176596},
       adsurl = {https://ui.adsabs.harvard.edu/abs/1995ApJ...455..468D}
}

@ARTICLE{Durovcikova2025a,
       author = {{{\v{D}}urov{\v{c}}{\'\i}kov{\'a}}, Dominika and {Eilers}, Anna-Christina and {Meyer}, Romain A. and {Farina}, Emanuele Paolo and {Ba{\~n}ados}, Eduardo and {Davies}, Frederick B. and {Hennawi}, Joseph F. and {Mazzucchelli}, Chiara and {Simcoe}, Robert A. and {Walter}, Fabian},
        title = "{Quasar lifetime measurements from extended Ly$\alpha$ nebulae at $z\sim 6$}",
      journal = {arXiv e-prints},
         year = 2025,
        month = apr,
          eid = {arXiv:2505.00080},
        pages = {arXiv:2505.00080},
archivePrefix = {arXiv},
       eprint = {2505.00080},
 primaryClass = {astro-ph.GA},
       adsurl = {https://ui.adsabs.harvard.edu/abs/2025arXiv250500080D}
}

@ARTICLE{Durovcikova2025b,
       author = {{{\v{D}}urov{\v{c}}{\'\i}kov{\'a}}, Dominika and {Eilers}, Anna-Christina and {Simcoe}, Robert A. and {Welsh}, Louise and {Meyer}, Romain A. and {Matthee}, Jorryt and {Ryan-Weber}, Emma V. and {Yue}, Minghao and {Katz}, Harley and {Satyavolu}, Sindhu and {Becker}, George and {Davies}, Frederick B. and {Farina}, Emanuele Paolo},
        title = "{An Extremely Metal-poor Ly{\ensuremath{\alpha}} Emitter Candidate at z = 6 Revealed through Absorption Spectroscopy}",
      journal = {\apjl},
         year = 2025,
        month = jul,
       volume = {987},
       number = {2},
          eid = {L33},
        pages = {L33},
          doi = {10.3847/2041-8213/ade71c},
archivePrefix = {arXiv},
       eprint = {2505.01499},
 primaryClass = {astro-ph.GA},
       adsurl = {https://ui.adsabs.harvard.edu/abs/2025ApJ...987L..33D}
}

@ARTICLE{Durovcikova2025c,
       author = {{{\v{D}}urov{\v{c}}{\'\i}kov{\'a}}, Dominika and {Eilers}, Anna-Christina and {Ishikawa}, Yuzo and {Yue}, Minghao and {Vestergaard}, Marianne and {Davies}, Frederick B. and {Schindler}, Jan-Torge and {Fan}, Xiaohui and {Arrigoni Battaia}, Fabrizio and {Volonteri}, Marta and {Simcoe}, Robert A. and {Hennawi}, Joseph F. and {Blecha}, Laura and {Andika}, Irham T. and {Bosman}, Sarah E.~I. and {Bieri}, Rebekka},
        title = "{BEES: Quasar Lifetime Measurements from Extended Rest-optical Emission Line Nebulae at z {\ensuremath{\sim}} 6}",
      journal = {\apj},
         year = 2026,
        month = may,
       volume = {1003},
       number = {1},
          eid = {17},
        pages = {17},
          doi = {10.3847/1538-4357/ae626b},
archivePrefix = {arXiv},
       eprint = {2510.09753},
 primaryClass = {astro-ph.GA},
       adsurl = {https://ui.adsabs.harvard.edu/abs/2026ApJ..1003...17D}
}

@article{Eilers2017,
 author = {{Eilers}, A.-C.   and {Davies}, F. B. and {Hennawi}, J. F. and {Prochaska}, J. X. and {Luki{\'c}}, Z.  and {Mazzucchelli}, C. },
 doi = {10.3847/1538-4357/aa6c60},
 issn = {0004-637X},
 issue = {1},
 journal = {\apj},
 month = {5},
 pages = {24},
 title = {Implications of $z\sim 6$ Quasar Proximity Zones for the Epoch of Reionization and Quasar Lifetimes},
 volume = {840},
 year = {2017}
}

@ARTICLE{Eilers2018b,
       author = {{Eilers}, Anna-Christina and {Hennawi}, Joseph F. and {Davies}, Frederick B.},
        title = "{First Spectroscopic Study of a Young Quasar}",
      journal = {\apj},
         year = 2018,
        month = nov,
       volume = {867},
       number = {1},
          eid = {30},
        pages = {30},
          doi = {10.3847/1538-4357/aae081},
archivePrefix = {arXiv},
       eprint = {1806.05691},
 primaryClass = {astro-ph.GA},
       adsurl = {https://ui.adsabs.harvard.edu/abs/2018ApJ...867...30E}
}

@article{Eilers2020,
 author = {{Eilers}, A.-C.   and {Hennawi}, J. F. and {Decarli}, R.  and {Davies}, F. B. and {Venemans}, B.  and {Walter}, F.  and {Ba{\~n}ados}, E.  and {Fan}, X.  and {Farina}, E. P. and {Mazzucchelli}, C.  and {Novak}, M.  and {Schindler}, J.-T.   and {Simcoe}, R. A. and {Wang}, F.  and {Yang}, J. },
 doi = {10.3847/1538-4357/aba52e},
 issn = {0004-637X},
 issue = {1},
 journal = {\apj},
 month = {9},
 pages = {37},
 title = {Detecting and Characterizing Young Quasars. I. Systemic Redshifts and Proximity Zone Measurements},
 volume = {900},
 year = {2020}
}

@ARTICLE{Eilers2021,
       author = {{Eilers}, Anna-Christina and {Hennawi}, Joseph F. and {Davies}, Frederick B. and {Simcoe}, Robert A.},
        title = "{Detecting and Characterizing Young Quasars. II. Four Quasars at z   6 with Lifetimes $<10^4$ Yr}",
      journal = {\apj},
         year = 2021,
        month = aug,
       volume = {917},
       number = {1},
          eid = {38},
        pages = {38},
          doi = {10.3847/1538-4357/ac0a76},
archivePrefix = {arXiv},
       eprint = {2106.04586},
 primaryClass = {astro-ph.GA},
       adsurl = {https://ui.adsabs.harvard.edu/abs/2021ApJ...917...38E}
}

@article{Eilers2023,
  author = {{Eilers}, Anna-Christina and {Simcoe}, Robert A. and {Yue}, Minghao and {Mackenzie}, Ruari and {Matthee}, Jorryt and {{\v{D}}urov{\v{c}}{\'\i}kov{\'a}}, Dominika and {Kashino}, Daichi and {Bordoloi}, Rongmon and {Lilly}, Simon J.},
        title = "{EIGER. III. JWST/NIRCam Observations of the Ultraluminous High-redshift Quasar J0100+2802}",
      journal = {\apj},
         year = 2023,
        month = jun,
       volume = {950},
       number = {1},
          eid = {68},
        pages = {68},
          doi = {10.3847/1538-4357/acd776},
archivePrefix = {arXiv},
       eprint = {2211.16261},
 primaryClass = {astro-ph.GA},
       adsurl = {https://ui.adsabs.harvard.edu/abs/2023ApJ...950...68E}
}

@article{Eilers2024,
 author = {{Eilers}, Anna-Christina and {Mackenzie}, Ruari and {Pizzati}, Elia and {Matthee}, Jorryt and {Hennawi}, Joseph F. and {Zhang}, Haowen and {Bordoloi}, Rongmon and {Kashino}, Daichi and {Lilly}, Simon J. and {Naidu}, Rohan P. and {Simcoe}, Robert A. and {Yue}, Minghao and {Frenk}, Carlos S. and {Helly}, John C. and {Schaller}, Matthieu and {Schaye}, Joop},
        title = "{EIGER. VI. The Correlation Function, Host Halo Mass, and Duty Cycle of Luminous Quasars at z {\ensuremath{\gtrsim}} 6}",
      journal = {\apj},
         year = 2024,
        month = oct,
       volume = {974},
       number = {2},
          eid = {275},
        pages = {275},
          doi = {10.3847/1538-4357/ad778b},
archivePrefix = {arXiv},
       eprint = {2403.07986},
 primaryClass = {astro-ph.GA},
       adsurl = {https://ui.adsabs.harvard.edu/abs/2024ApJ...974..275E}
}

@article{Fabian2012,
 author = {{Fabian}, A. },
 doi = {10.1146/annurev-astro-081811-125521},
 issn = {0066-4146},
 issue = {1},
 journal = {\araa},
 month = {9},
 pages = {455-489},
 title = {Observational Evidence of Active Galactic Nuclei Feedback},
 url = {https://www.annualreviews.org/doi/10.1146/annurev-astro-081811-125521},
 volume = {50},
 year = {2012}
}

@ARTICLE{Faisst2026,
       author = {{Faisst}, Andreas L. and {Liu}, Lun-Jun and {Dubois}, Yohan and {Nakazato}, Yurina and {Osman}, Omima and {Pallottini}, Andrea and {Vallini}, Livia and {Fujimoto}, Seiji and {Mobasher}, Bahram and {Wang}, Wuji and {Lin}, Yu-Heng and {Amor{\'\i}n}, Ricardo O. and {Aravena}, Manuel and {Assef}, R.~J. and {Battisti}, Andrew J. and {B{\'e}thermin}, Matthieu and {Boquien}, M{\'e}d{\'e}ric and {Cassata}, Paolo and {da Cunha}, Elisabete and {Dam}, Poulomi and {de Lucia}, Gabriella and {De Looze}, Ilse and {Dessauges-Zavadsky}, Miroslava and {Ferrara}, Andrea and {Finner}, Kyle and {Fontanot}, Fabio and {Ginolfi}, Michele and {G{\'o}mez-Espinoza}, Diego A. and {Gruppioni}, Carlotta and {Guti{\'e}rrez-Vera}, Nicol and {Hadi}, Ali and {Herrera-Camus}, Rodrigo and {Hirschmann}, Michaela and {Ibar}, Eduardo and {Inami}, Hanae and {Kartaltepe}, Jeyhan S. and {Koekemoer}, Anton M. and {Kohandel}, Mahsa and {Lee}, Lilian L. and {Li}, Yuan and {Molina}, Juan and {Nanni}, Ambra and {Narayanan}, Desika and {Pozzi}, Francesca and {Relano}, Monica and {Romano}, Michael and {Sanders}, David B. and {Silverman}, John D. and {Sommovigo}, Laura and {Spilker}, Justin and {Tsujita}, Akiyoshi and {{\"U}bler}, Hannah and {G.~C.}, Keerthi Vasan and {Veraldi}, Enrico and {Villanueva}, Vincente and {Xie}, Lizhi and {Zamorani}, Gianni},
        title = "{The ALPINE-CRISTAL-JWST Survey: The Fast Metal Enrichment of Massive Galaxies at z {\ensuremath{\sim}} 5}",
      journal = {\apj},
         year = 2026,
        month = jun,
       volume = {1004},
       number = {1},
          eid = {22},
        pages = {22},
          doi = {10.3847/1538-4357/ae6645},
archivePrefix = {arXiv},
       eprint = {2510.16106},
 primaryClass = {astro-ph.GA},
       adsurl = {https://ui.adsabs.harvard.edu/abs/2026ApJ..1004...22F}
}

@article{FanX2006b,
 author = {{Fan}, X.  and {Carilli}, C.  and {Keating}, B. },
 doi = {10.1146/annurev.astro.44.051905.092514},
 issn = {0066-4146},
 issue = {1},
 journal = {\araa},
 month = {9},
 pages = {415-462},
 title = {Observational Constraints on Cosmic Reionization},
 url = {https://www.annualreviews.org/doi/10.1146/annurev.astro.44.051905.092514},
 volume = {44},
 year = {2006}
}

@article{FanX2023,
 author = {{Fan}, X.  and {Ba{\~n}ados}, E.  and {Simcoe}, R. A.},
 doi = {10.1146/annurev-astro-052920-102455},
 issn = {0066-4146},
 issue = {1},
 journal = {\araa},
 month = {8},
 pages = {373-426},
 title = {Quasars and the Intergalactic Medium at Cosmic Dawn},
 volume = {61},
 year = {2023}
}

@article{Filippenko2003,
       author = {{Filippenko}, A.~V.},
        title = "{LINERs and their Physical Mechanisms}",
    booktitle = {Active Galactic Nuclei: From Central Engine to Host Galaxy},
         year = 2003,
       editor = {{Collin}, Suzy and {Combes}, Francoise and {Shlosman}, Isaac},
       series = {Astronomical Society of the Pacific Conference Series},
       volume = {290},
        month = jan,
        pages = {369},
          doi = {10.48550/arXiv.astro-ph/0307137},
archivePrefix = {arXiv},
       eprint = {astro-ph/0307137},
 primaryClass = {astro-ph},
       adsurl = {https://ui.adsabs.harvard.edu/abs/2003ASPC..290..369F}
}

@ARTICLE{Finkelstein2024,
       author = {{Finkelstein}, Steven L. and {Leung}, Gene C.~K. and {Bagley}, Micaela B. and {Dickinson}, Mark and {Ferguson}, Henry C. and {Papovich}, Casey and {Akins}, Hollis B. and {Arrabal Haro}, Pablo and {Dav{\'e}}, Romeel and {Dekel}, Avishai and {Kartaltepe}, Jeyhan S. and {Kocevski}, Dale D. and {Koekemoer}, Anton M. and {Pirzkal}, Nor and {Somerville}, Rachel S. and {Yung}, L.~Y. Aaron and {Amor{\'\i}n}, Ricardo O. and {Backhaus}, Bren E. and {Behroozi}, Peter and {Bisigello}, Laura and {Bromm}, Volker and {Casey}, Caitlin M. and {Ch{\'a}vez Ortiz}, {\'O}scar A. and {Cheng}, Yingjie and {Chworowsky}, Katherine and {Cleri}, Nikko J. and {Cooper}, M.~C. and {Davis}, Kelcey and {de la Vega}, Alexander and {Elbaz}, David and {Franco}, Maximilien and {Fontana}, Adriano and {Fujimoto}, Seiji and {Giavalisco}, Mauro and {Grogin}, Norman A. and {Holwerda}, Benne W. and {Huertas-Company}, Marc and {Hirschmann}, Michaela and {Iyer}, Kartheik G. and {Jogee}, Shardha and {Jung}, Intae and {Larson}, Rebecca L. and {Lucas}, Ray A. and {Mobasher}, Bahram and {Morales}, Alexa M. and {Morley}, Caroline V. and {Mukherjee}, Sagnick and {P{\'e}rez-Gonz{\'a}lez}, Pablo G. and {Ravindranath}, Swara and {Rodighiero}, Giulia and {Rowland}, Melanie J. and {Tacchella}, Sandro and {Taylor}, Anthony J. and {Trump}, Jonathan R. and {Wilkins}, Stephen M.},
        title = "{The Complete CEERS Early Universe Galaxy Sample: A Surprisingly Slow Evolution of the Space Density of Bright Galaxies at z {\ensuremath{\sim}} 8.5{\textendash}14.5}",
      journal = {\apjl},
         year = 2024,
        month = jul,
       volume = {969},
       number = {1},
          eid = {L2},
        pages = {L2},
          doi = {10.3847/2041-8213/ad4495},
archivePrefix = {arXiv},
       eprint = {2311.04279},
 primaryClass = {astro-ph.GA},
       adsurl = {https://ui.adsabs.harvard.edu/abs/2024ApJ...969L...2F}
}

@article{Gardner2006,
 author = {{Gardner}, J. P. and {Mather}, J. C. and {Clampin}, M.  and {Doyon}, R.  and {Greenhouse}, M. A. and {Hammel}, H. B. and {Hutchings}, J. B. and {Jakobsen}, P.  and {Lilly}, S. J. and {Long}, K. S. and {Lunine}, J. I. and {Mccaughrean}, M. J. and {Mountain}, M.  and {Nella}, J.  and {Rieke}, G. H. and {Rieke}, M. J. and {Rix}, H.-W.   and {Smith}, E. P. and {Sonneborn}, G.  and {Stiavelli}, M.  and {Stockman}, H. S. and {Windhorst}, R. A. and {Wright}, G. S.},
 doi = {10.1007/s11214-006-8315-7},
 issn = {0038-6308},
 issue = {4},
 journal = {Space Science Reviews},
 month = {4},
 pages = {485-606},
 title = {The James Webb Space Telescope},
 url = {https://link.springer.com/10.1007/s11214-006-8315-7},
 volume = {123},
 year = {2006}
}

@ARTICLE{Habouzit2022,
       author = {{Habouzit}, M{\'e}lanie and {Onoue}, Masafusa and {Ba{\~n}ados}, Eduardo and {Neeleman}, Marcel and {Angl{\'e}s-Alc{\'a}zar}, Daniel and {Walter}, Fabian and {Pillepich}, Annalisa and {Dav{\'e}}, Romeel and {Jahnke}, Knud and {Dubois}, Yohan},
        title = "{Co-evolution of massive black holes and their host galaxies at high redshift: discrepancies from six cosmological simulations and the key role of JWST}",
      journal = {\mnras},
         year = 2022,
        month = apr,
       volume = {511},
       number = {3},
        pages = {3751-3767},
          doi = {10.1093/mnras/stac225},
archivePrefix = {arXiv},
       eprint = {2201.09892},
 primaryClass = {astro-ph.CO},
       adsurl = {https://ui.adsabs.harvard.edu/abs/2022MNRAS.511.3751H}
}

@ARTICLE{Harikane2023b,
       author = {{Harikane}, Yuichi and {Zhang}, Yechi and {Nakajima}, Kimihiko and {Ouchi}, Masami and {Isobe}, Yuki and {Ono}, Yoshiaki and {Hatano}, Shun and {Xu}, Yi and {Umeda}, Hiroya},
        title = "{A JWST/NIRSpec First Census of Broad-line AGNs at z = 4-7: Detection of 10 Faint AGNs with M $_{BH}$ {}10$^{6}$-{}10$^{8}$ M $_{{\ensuremath{\odot}}}$ and Their Host Galaxy Properties}",
      journal = {\apj},
         year = 2023,
        month = dec,
       volume = {959},
       number = {1},
          eid = {39},
        pages = {39},
          doi = {10.3847/1538-4357/ad029e},
archivePrefix = {arXiv},
       eprint = {2303.11946},
 primaryClass = {astro-ph.GA},
       adsurl = {https://ui.adsabs.harvard.edu/abs/2023ApJ...959...39H}
}

@ARTICLE{Harikane2023a,
       author = {{Harikane}, Yuichi and {Ouchi}, Masami and {Oguri}, Masamune and {Ono}, Yoshiaki and {Nakajima}, Kimihiko and {Isobe}, Yuki and {Umeda}, Hiroya and {Mawatari}, Ken and {Zhang}, Yechi},
        title = "{A Comprehensive Study of Galaxies at z   9-16 Found in the Early JWST Data: Ultraviolet Luminosity Functions and Cosmic Star Formation History at the Pre-reionization Epoch}",
      journal = {\apjs},
         year = 2023,
        month = mar,
       volume = {265},
       number = {1},
          eid = {5},
        pages = {5},
          doi = {10.3847/1538-4365/acaaa9},
archivePrefix = {arXiv},
       eprint = {2208.01612},
 primaryClass = {astro-ph.GA},
       adsurl = {https://ui.adsabs.harvard.edu/abs/2023ApJS..265....5H}
}

@article{Harrison2018,
 author = {{Harrison}, C.  and {Costa}, T.  and {Tadhunter}, C.  and {Flütsch}, A.  and {Kakkad}, D.  and {Perna}, M.  and {Vietri}, G. },
 doi = {10.1038/s41550-018-0403-6},
 journal = {Nature Astronomy},
 month = {2},
 pages = {198-205},
 title = {AGN outflows and feedback twenty years on},
 volume = {2},
 year = {2018}
}

@ARTICLE{Ho2008,
       author = {{Ho}, L.~C.},
        title = "{Nuclear activity in nearby galaxies.}",
      journal = {\araa},
         year = 2008,
        month = sep,
       volume = {46},
        pages = {475-539},
          doi = {10.1146/annurev.astro.45.051806.110546},
archivePrefix = {arXiv},
       eprint = {0803.2268},
 primaryClass = {astro-ph},
       adsurl = {https://ui.adsabs.harvard.edu/abs/2008ARA&A..46..475H}
}

@article{Inayoshi2020,
 author = {{Inayoshi}, K.  and {Visbal}, E.  and {Haiman}, Z. },
 doi = {10.1146/annurev-astro-120419-014455},
 issn = {0066-4146},
 issue = {1},
 journal = {\araa},
 month = {8},
 pages = {27-97},
 title = {The Assembly of the First Massive Black Holes},
 url = {https://www.annualreviews.org/doi/10.1146/annurev-astro-120419-014455},
 volume = {58},
 year = {2020}
}

@article{Ishikawa2025a,
       author = {{Ishikawa}, Yuzo and {Zakamska}, Nadia L. and {Shen}, Yue and {Liu}, Xin and {Chen}, Yu-Ching and {Hwang}, Hsiang-Chih and {Vayner}, Andrey and {Rupke}, David S.~N. and {Veilleux}, Sylvain and {Wylezalek}, Dominika and {Gross}, Arran C. and {Sankar}, Swetha and {Diachenko}, Nadiia},
        title = "{VODKA-JWST: Synchronized Growth of Two Supermassive Black Holes in a Massive Gas Disk? A 3.8 kpc Separation Dual Quasar at Cosmic Noon with the NIRSpec Integral Field Unit}",
      journal = {\apj},
         year = 2025,
        month = mar,
       volume = {982},
       number = {1},
          eid = {22},
        pages = {22},
          doi = {10.3847/1538-4357/adb4ee},
archivePrefix = {arXiv},
       eprint = {2403.08098},
 primaryClass = {astro-ph.GA},
       adsurl = {https://ui.adsabs.harvard.edu/abs/2025ApJ...982...22I}
}

@article{Jakobsen2022,
 author = {{Jakobsen}, P.  and {Ferruit}, P.  and {Oliveira}, C. A. d. and {Arribas}, S.  and {Bagnasco}, G.  and {Barho}, R.  and {Beck}, T. L. and {Birkmann}, S.  and {Böker}, T.  and {Bunker}, A. J. and {Charlot}, S.  and {Jong}, P. d. and {Marchi}, G. d. and {Ehrenwinkler}, R.  and {Falcolini}, M.  and {Fels}, R.  and {Franx}, M.  and {Franz}, D.  and {Funke}, M.  and {Giardino}, G.  and {Gnata}, X.  and {Holota}, W.  and {Honnen}, K.  and {Jensen}, P. L. and {Jentsch}, M.  and {Johnson}, T.  and {Jollet}, D.  and {Karl}, H.  and {Kling}, G.  and {Köhler}, J.  and {Kolm}, M.-G.   and {Kumari}, N.  and {Lander}, M. E. and {Lemke}, R.  and {López-Caniego}, M.  and {Lützgendorf}, N.  and {Maiolino}, R.  and {Manjavacas}, E.  and {Marston}, A.  and {Maschmann}, M.  and {Maurer}, R.  and {Messerschmidt}, B.  and {Moseley}, S. H. and {Mosner}, P.  and {Mott}, D. B. and {Muzerolle}, J.  and {Pirzkal}, N.  and {Pittet}, J.-F.   and {Plitzke}, A.  and {Posselt}, W.  and {Rapp}, B.  and {Rauscher}, B. J. and {Rawle}, T.  and {Rix}, H.-W.   and {Rödel}, A.  and {Rumler}, P.  and {Sabbi}, E.  and {Salvignol}, J.-C.   and {Schmid}, T.  and {Sirianni}, M.  and {Smith}, C.  and {Strada}, P.  and {Plate}, M. t. and {Valenti}, J.  and {Wettemann}, T.  and {Wiehe}, T.  and {Wiesmayer}, M.  and {Willott}, C. J. and {Wright}, R.  and {Zeidler}, P.  and {Zincke}, C. },
 doi = {10.1051/0004-6361/202142663},
 issn = {0004-6361},
 journal = {\aap},
 month = {5},
 pages = {A80},
 title = {The Near-Infrared Spectrograph (NIRSpec) on the James Webb Space Telescope},
 url = {https://www.aanda.org/10.1051/0004-6361/202142663},
 volume = {661},
 year = {2022}
}

@software{jwst1-17-1,
  author       = {Bushouse, Howard and
                  Eisenhamer, Jonathan and
                  Dencheva, Nadia and
                  Davies, James and
                  Greenfield, Perry and
                  Morrison, Jane and
                  Hodge, Phil and
                  Simon, Bernie and
                  Grumm, David and
                  Droettboom, Michael and
                  Slavich, Edward and
                  Sosey, Megan and
                  Pauly, Tyler and
                  Miller, Todd and
                  Jedrzejewski, Robert and
                  Hack, Warren and
                  Davis, David and
                  Crawford, Steven and
                  Law, David and
                  Gordon, Karl and
                  Regan, Michael and
                  Cara, Mihai and
                  MacDonald, Ken and
                  Bradley, Larry and
                  Shanahan, Clare and
                  Jamieson, William and
                  Teodoro, Mairan and
                  Williams, Thomas and
                  Pena-Guerrero, Maria and
                  Graham, Brett and
                  Molter, Edward and
                  Brandt, Timothy and
                  Hayes, Christian and
                  Cooper, Rachel and
                  Clarke, Melanie and
                  Filippazzo, Joseph},
  title        = {JWST Calibration Pipeline},
  month        = jan,
  year         = 2025,
  publisher    = {Zenodo},
  version      = {1.17.1},
  doi          = {10.5281/zenodo.14597407},
  url          = {https://doi.org/10.5281/zenodo.14597407},
  swhid        = {swh:1:dir:cc55d7cec1680966ddae2723438fe2a89337f7b0
                   ;origin=https://doi.org/10.5281/zenodo.6984365;vis
                   it=swh:1:snp:01e2effda07e490e29fd7f2045e16333ae12c
                   043;anchor=swh:1:rel:182f90950ee802033d7e75317cb89
                   b9c9a3c993f;path=spacetelescope-jwst-e34c0fb
                  },
}

@article{Kashino2023,
 author = {{Kashino}, D.  and {Lilly}, S. J. and {Matthee}, J.  and {Eilers}, A.-C.   and {Mackenzie}, R.  and {Bordoloi}, R.  and {Simcoe}, R. A.},
 doi = {10.3847/1538-4357/acc588},
 issn = {0004-637X},
 issue = {1},
 journal = {\apj},
 month = {6},
 pages = {66},
 title = {EIGER. I. A Large Sample of [O iii]-emitting Galaxies at $5.3<z< 6.9$ and Direct Evidence for Local Reionization by Galaxies},
 volume = {950},
 year = {2023}
}

@article{Kauffmann2003,
 author = {{Kauffmann}, G.  and {Heckman}, T. M. and {Tremonti}, C.  and {Brinchmann}, J.  and {Charlot}, S.  and {White}, S. D. M. and {Ridgway}, S. E. and {Brinkmann}, J.  and {Fukugita}, M.  and {Hall}, P. B. and {Ivezi{\'c}}, {\v{Z}}.  and {Richards}, G. T. and {Schneider}, D. P.},
 doi = {10.1111/j.1365-2966.2003.07154.x},
 issn = {00358711},
 issue = {4},
 journal = {\mnras},
 month = {12},
 pages = {1055-1077},
 title = {The host galaxies of active galactic nuclei},
 url = {https://academic.oup.com/mnras/article-lookup/doi/10.1111/j.1365-2966.2003.07154.x},
 volume = {346},
 year = {2003}
}

@article{Kennicutt1998,
 author = {{Kennicutt}, R. C.},
 doi = {10.1146/annurev.astro.36.1.189},
 issn = {0066-4146},
 issue = {1},
 journal = {\araa},
 month = {9},
 pages = {189-231},
 title = {STAR FORMATION IN GALAXIES ALONG THE HUBBLE SEQUENCE},
 url = {https://www.annualreviews.org/doi/10.1146/annurev.astro.36.1.189},
 volume = {36},
 year = {1998}
}

@article{Kewley2001,
 author = {{Kewley}, L. J. and {Dopita}, M. A. and {Sutherland}, R. S. and {Heisler}, C. A. and {Trevena}, J. },
 doi = {10.1086/321545},
 issn = {0004-637X},
 issue = {1},
 journal = {\apj},
 month = {7},
 pages = {121-140},
 title = {Theoretical Modeling of Starburst Galaxies},
 url = {https://iopscience.iop.org/article/10.1086/321545},
 volume = {556},
 year = {2001}
}

@article{Kewley2013b,
 author = {{Kewley}, L. J. and {Maier}, C.  and {Yabe}, K.  and {Ohta}, K.  and {Akiyama}, M.  and {Dopita}, M. A. and {Yuan}, T. },
 doi = {10.1088/2041-8205/774/1/L10},
 issn = {2041-8205},
 issue = {1},
 journal = {\apj},
 month = {8},
 pages = {L10},
 title = {THE COSMIC BPT DIAGRAM: CONFRONTING THEORY WITH OBSERVATIONS},
 url = {https://iopscience.iop.org/article/10.1088/2041-8205/774/1/L10},
 volume = {774},
 year = {2013}
}

@ARTICLE{Khostovan2025,
       author = {{Khostovan}, Ali Ahmad and {Sanders}, Ryan L. and {Shapley}, Alice E. and {Topping}, Michael W. and {Reddy}, Naveen A. and {Garcia}, Alex M. and {Berg}, Danielle A. and {Clarke}, Leonardo and {Cullen}, Fergus and {Ellis}, Richard S. and {F{\"o}rster Schreiber}, N.~M. and {Glazebrook}, Karl and {Jones}, Tucker and {McLeod}, Derek J. and {Pahl}, Anthony J. and {Pettini}, Max and {Torrey}, Paul},
        title = "{The AURORA Survey: The Mass -- Metallicity and Fundamental Metallicity Relations at $z \sim 2.3$ Based Purely on Direct $T_e$ Metallicities}",
      journal = {arXiv e-prints},
         year = 2025,
        month = dec,
          eid = {arXiv:2512.16989},
        pages = {arXiv:2512.16989},
          doi = {10.48550/arXiv.2512.16989},
archivePrefix = {arXiv},
       eprint = {2512.16989},
 primaryClass = {astro-ph.GA},
       adsurl = {https://ui.adsabs.harvard.edu/abs/2025arXiv251216989K}
}

@ARTICLE{KingPounds2015,
       author = {{King}, Andrew and {Pounds}, Ken},
        title = "{Powerful Outflows and Feedback from Active Galactic Nuclei}",
      journal = {\araa},
         year = 2015,
        month = aug,
       volume = {53},
        pages = {115-154},
          doi = {10.1146/annurev-astro-082214-122316},
archivePrefix = {arXiv},
       eprint = {1503.05206},
 primaryClass = {astro-ph.GA},
       adsurl = {https://ui.adsabs.harvard.edu/abs/2015ARA&A..53..115K}
}

@article{KormendyHo2013,
 author = {{Kormendy}, J.  and {Ho}, L. C.},
 doi = {10.1146/annurev-astro-082708-101811},
 issn = {0066-4146},
 issue = {1},
 journal = {\araa},
 month = {8},
 pages = {511-653},
 title = {Coevolution (Or Not) of Supermassive Black Holes and Host Galaxies},
 url = {https://www.annualreviews.org/doi/10.1146/annurev-astro-082708-101811},
 volume = {51},
 year = {2013}
}

@ARTICLE{LiJ2025,
    author = {{Li}, Junyao and {Silverman}, John D. and {Shen}, Yue and {Volonteri}, Marta and {Jahnke}, Knud and {Zhuang}, Ming-Yang and {Scoggins}, Matthew T. and {Ding}, Xuheng and {Harikane}, Yuichi and {Onoue}, Masafusa and {Tanaka}, Takumi S.},
    title = "{Tip of the Iceberg: Overmassive Black Holes at $4 < z < 7$ Found by JWST Are Not Inconsistent with the Local  Relation}",
  journal = {\apj},
     year = 2025,
    month = mar,
   volume = {981},
   number = {1},
      eid = {19},
    pages = {19},
      doi = {10.3847/1538-4357/ada603},
archivePrefix = {arXiv},
   eprint = {2403.00074},
primaryClass = {astro-ph.GA},
   adsurl = {https://ui.adsabs.harvard.edu/abs/2025ApJ...981...19L}
}

@ARTICLE{LiuW2024,
       author = {{Liu}, Weizhe and {Fan}, Xiaohui and {Yang}, Jinyi and {Ba{\~n}ados}, Eduardo and {Wang}, Feige and {Wolf}, Julien and {Barth}, Aaron J. and {Costa}, Tiago and {Decarli}, Roberto and {Eilers}, Anna-Christina and {Loiacono}, Federica and {Shen}, Yue and {Farina}, Emanuele Paolo and {Jin}, Xiangyu and {Jun}, Hyunsung D. and {Li}, Mingyu and {Lupi}, Alessandro and {Marshall}, Madeline A. and {Pan}, Zhiwei and {Pudoka}, Maria and {Zhuang}, Ming-Yang and {Champagne}, Jaclyn B. and {Li}, Huan and {Sun}, Fengwu and {Tee}, Wei Leong and {Vayner}, Andrey and {Zhang}, Haowen},
        title = "{Fast Outflow in the Host Galaxy of the Luminous $z=7.5$ Quasar J1007$+$2115}",
      journal = {arXiv e-prints},
         year = 2024,
        month = sep,
          eid = {arXiv:2409.13189},
        pages = {arXiv:2409.13189},
          doi = {10.48550/arXiv.2409.13189},
archivePrefix = {arXiv},
       eprint = {2409.13189},
 primaryClass = {astro-ph.GA},
       adsurl = {https://ui.adsabs.harvard.edu/abs/2024arXiv240913189L}
}

@ARTICLE{LiuW2026,
       author = {{Liu}, Weizhe and {Fan}, Xiaohui and {Li}, Huan and {Green}, Richard and {Yang}, Jinyi and {Jin}, Xiangyu and {Lyu}, Jianwei and {Pudoka}, Maria and {Zhu}, Yongda and {Ba{\~n}ados}, Eduardo and {Belladitta}, Silvia and {Connor}, Thomas and {Costa}, Tiago and {Decarli}, Roberto and {Eilers}, Anna-Christina and {Jun}, Hyunsung D. and {Marshall}, Madeline A. and {Mazzucchelli}, Chiara and {Schindler}, Jan-Torge and {Shen}, Yue and {Veilleux}, Sylvain and {Wolf}, Julien and {Zhang}, Huanian and {Zhuang}, Mingyang and {Zou}, Siwei and {Li}, Mingyu},
        title = "{Extreme galaxy-scale outflows are frequent among luminous early quasars}",
      journal = {\nat},
         year = 2026,
        month = may,
       volume = {653},
       number = {8114},
        pages = {368-372},
          doi = {10.1038/s41586-026-10477-9},
archivePrefix = {arXiv},
       eprint = {2509.08793},
 primaryClass = {astro-ph.GA},
       adsurl = {https://ui.adsabs.harvard.edu/abs/2026Natur.653..368L}
}

@ARTICLE{LiuW2025b,
       author = {{Liu}, Weizhe and {Fan}, Xiaohui and {Li}, Huan and {Green}, Richard and {Champagne}, Jaclyn B. and {Jin}, Xiangyu and {Lyu}, Jianwei and {Pudoka}, Maria and {Tee}, Wei Leong and {Wang}, Feige and {Yang}, Jinyi and {Zhu}, Yongda and {Abdessalam}, Nayera},
        title = "{A JWST/NIRSpec Integral Field Unit Survey of Luminous Quasars at z \raisebox{-0.5ex}\textasciitilde 5-6 (Q-IFU): Rest-frame Optical Nuclear Properties and Extended Nebulae}",
      journal = {arXiv e-prints},
         year = 2025,
        month = nov,
          eid = {arXiv:2511.06085},
        pages = {arXiv:2511.06085},
          doi = {10.48550/arXiv.2511.06085},
archivePrefix = {arXiv},
       eprint = {2511.06085},
 primaryClass = {astro-ph.GA},
       adsurl = {https://ui.adsabs.harvard.edu/abs/2025arXiv251106085L}
}

@article{Maiolino2024,
 author = {{Maiolino}, R.  and {Scholtz}, J.  and {Witstok}, J.  and {Carniani}, S.  and {D’Eugenio}, F.  and {Graaff}, A. d. and {Übler}, H.  and {Tacchella}, S.  and {Curtis-Lake}, E.  and {Arribas}, S.  and {Bunker}, A.  and {Charlot}, S.  and {Chevallard}, J.  and {Curti}, M.  and {Looser}, T. J. and {Maseda}, M. V. and {Rawle}, T. D. and {Pino}, B. R. d. and {Willott}, C. J. and {Egami}, E.  and {Eisenstein}, D. J. and {Hainline}, K. N. and {Robertson}, B.  and {Williams}, C. C. and {Willmer}, C. N. A. and {Baker}, W. M. and {Boyett}, K.  and {DeCoursey}, C.  and {Fabian}, A. C. and {Helton}, J. M. and {Ji}, Z.  and {Jones}, G. C. and {Kumari}, N.  and {Laporte}, N.  and {Nelson}, E. J. and {Perna}, M.  and {Sandles}, L.  and {Shivaei}, I.  and {Sun}, F. },
 doi = {10.1038/s41586-024-07052-5},
 issn = {0028-0836},
 issue = {8002},
 journal = {Nature},
 month = {3},
 pages = {59-63},
 title = {A small and vigorous black hole in the early Universe},
 volume = {627},
 year = {2024}
}

@ARTICLE{Marino2013,
       author = {{Marino}, R.~A. and {Rosales-Ortega}, F.~F. and {S{\'a}nchez}, S.~F. and {Gil de Paz}, A. and {V{\'\i}lchez}, J. and {Miralles-Caballero}, D. and {Kehrig}, C. and {P{\'e}rez-Montero}, E. and {Stanishev}, V. and {Iglesias-P{\'a}ramo}, J. and {D{\'\i}az}, A.~I. and {Castillo-Morales}, A. and {Kennicutt}, R. and {L{\'o}pez-S{\'a}nchez}, A.~R. and {Galbany}, L. and {Garc{\'\i}a-Benito}, R. and {Mast}, D. and {Mendez-Abreu}, J. and {Monreal-Ibero}, A. and {Husemann}, B. and {Walcher}, C.~J. and {Garc{\'\i}a-Lorenzo}, B. and {Masegosa}, J. and {Del Olmo Orozco}, A. and {Mour{\~a}o}, A.~M. and {Ziegler}, B. and {Moll{\'a}}, M. and {Papaderos}, P. and {S{\'a}nchez-Bl{\'a}zquez}, P. and {Gonz{\'a}lez Delgado}, R.~M. and {Falc{\'o}n-Barroso}, J. and {Roth}, M.~M. and {van de Ven}, G. and {CALIFA Team}},
        title = "{The O3N2 and N2 abundance indicators revisited: improved calibrations based on CALIFA and T$_{e}$-based literature data}",
      journal = {\aap},
         year = 2013,
        month = nov,
       volume = {559},
          eid = {A114},
        pages = {A114},
          doi = {10.1051/0004-6361/201321956},
archivePrefix = {arXiv},
       eprint = {1307.5316},
 primaryClass = {astro-ph.CO},
       adsurl = {https://ui.adsabs.harvard.edu/abs/2013A&A...559A.114M}
}

@article{Marshall2023,
 author = {{Marshall}, M. A. and {Perna}, M.  and {Willott}, C. J. and {Maiolino}, R.  and {Scholtz}, J.  and {Übler}, H.  and {Carniani}, S.  and {Arribas}, S.  and {Lützgendorf}, N.  and {Bunker}, A. J. and {Charlot}, S.  and {Ferruit}, P.  and {Jakobsen}, P.  and {Rix}, H.-W.   and {Pino}, B. R. D. and {Böker}, T.  and {Cameron}, A. J. and {Cresci}, G.  and {Curtis-Lake}, E.  and {Jones}, G. C. and {Kumari}, N.  and {Pérez-González}, P. G. and {Reed}, S. L.},
 doi = {10.1051/0004-6361/202346113},
 issn = {0004-6361},
 journal = {\aap},
 month = {10},
 pages = {A191},
 title = {GA-NIFS: Black hole and host galaxy properties of two $z \simeq 6.8$ quasars from the NIRSpec IFU},
 volume = {678},
 year = {2023}
}

@ARTICLE{Marshall2024,
       author = {{Marshall}, Madeline A. and {Yue}, Minghao and {Eilers}, Anna-Christina and {Scholtz}, Jan and {Perna}, Michele and {Willott}, Chris J. and {Maiolino}, Roberto and {{\"U}bler}, Hannah and {Arribas}, Santiago and {Bunker}, Andrew J. and {Charlot}, Stephane and {Rodr{\'\i}guez Del Pino}, Bruno and {B{\"o}ker}, Torsten and {Carniani}, Stefano and {Circosta}, Chiara and {Cresci}, Giovanni and {D'Eugenio}, Francesco and {Jones}, Gareth C. and {Venturi}, Giacomo and {Bordoloi}, Rongmon and {Kashino}, Daichi and {Mackenzie}, Ruari and {Matthee}, Jorryt and {Naidu}, Rohan and {Simcoe}, Robert A.},
        title = "{GA-NIFS \& EIGER: A merging quasar host at $z=7$ with an overmassive black hole}",
      journal = {arXiv e-prints},
         year = 2024,
        month = oct,
          eid = {arXiv:2410.11035},
        pages = {arXiv:2410.11035},
          doi = {10.48550/arXiv.2410.11035},
archivePrefix = {arXiv},
       eprint = {2410.11035},
 primaryClass = {astro-ph.GA},
       adsurl = {https://ui.adsabs.harvard.edu/abs/2024arXiv241011035M}
}

@ARTICLE{Marshall2025,
       author = {{Marshall}, Madeline A. and {Windhorst}, Rogier A. and {Ferrami}, Giovanni and {Willner}, S.~P. and {Polletta}, Maria and {Keel}, William C. and {Fazio}, Giovanni G. and {Cohen}, Seth H. and {Carleton}, Timothy and {Jansen}, Rolf A. and {Honor}, Rachel and {Ortiz}, III, Rafael and {Summers}, Jake and {D'Silva}, Jordan C.~J. and {Koekemoer}, Anton M. and {Coe}, Dan and {Conselice}, Christopher J. and {Diego}, Jose M. and {Driver}, Simon P. and {Frye}, Brenda and {Grogin}, Norman A. and {Pirzkal}, Nor and {Robotham}, Aaron and {Ryan}, Jr., Russell E. and {Willmer}, Christopher N.~A. and {Yan}, Haojing and {Ricotti}, Massimo and {Zitrin}, Adi and {Adams}, Nathan J. and {Cheng}, Cheng and {Wyithe}, J. Stuart B. and {Lim}, Jeremy and {Perna}, Michele and {{\"U}bler}, Hannah and {Willott}, Chris J. and {Jones}, Gareth and {Scholtz}, Jan and {Mechtley}, Mira},
        title = "{JWST's PEARLS: A $z=6$ Quasar in a Train-Wreck Galaxy Merger System}",
      journal = {arXiv e-prints},
         year = 2025,
        month = feb,
          eid = {arXiv:2502.20550},
        pages = {arXiv:2502.20550},
          doi = {10.48550/arXiv.2502.20550},
archivePrefix = {arXiv},
       eprint = {2502.20550},
 primaryClass = {astro-ph.GA},
       adsurl = {https://ui.adsabs.harvard.edu/abs/2025arXiv250220550M}
}

@article{Mortlock2011,
 author = {{Mortlock}, D. J. and {Warren}, S. J. and {Venemans}, B. P. and {Patel}, M.  and {Hewett}, P. C. and {McMahon}, R. G. and {Simpson}, C.  and {Theuns}, T.  and {Gonzáles-Solares}, E. A. and {Adamson}, A.  and {Dye}, S.  and {Hambly}, N. C. and {Hirst}, P.  and {Irwin}, M. J. and {Kuiper}, E.  and {Lawrence}, A.  and {Röttgering}, H. J. A.},
 doi = {10.1038/nature10159},
 issn = {0028-0836},
 issue = {7353},
 journal = {Nature},
 month = {6},
 pages = {616-619},
 title = {A luminous quasar at a redshift of z = 7.085},
 url = {https://www.nature.com/articles/nature10159},
 volume = {474},
 year = {2011}
}

@book{Osterbrock2006,
       author = {{Osterbrock}, Donald E. and {Ferland}, Gary J.},
        title = "{Astrophysics of gaseous nebulae and active galactic nuclei}",
         year = 2006,
       adsurl = {https://ui.adsabs.harvard.edu/abs/2006agna.book.....O}
}

@ARTICLE{Pacucci2023,
       author = {{Pacucci}, Fabio and {Nguyen}, Bao and {Carniani}, Stefano and {Maiolino}, Roberto and {Fan}, Xiaohui},
        title = "{JWST CEERS and JADES Active Galaxies at z = 4-7 Violate the Local M-M$_{\star}$ Relation at $>3\sigma$: Implications for Low-mass Black Holes and Seeding Models}",
      journal = {\apjl},
         year = 2023,
        month = nov,
       volume = {957},
       number = {1},
          eid = {L3},
        pages = {L3},
          doi = {10.3847/2041-8213/ad0158},
archivePrefix = {arXiv},
       eprint = {2308.12331},
 primaryClass = {astro-ph.GA},
       adsurl = {https://ui.adsabs.harvard.edu/abs/2023ApJ...957L...3P}
}

@article{Pacucci2024,
   author = {{Pacucci}, Fabio and {Loeb}, Abraham},
        title = "{The Redshift Evolution of the M $_{{\textbullet}}${\textendash}M $_{{\ensuremath{\star}}}$ Relation for JWST's Supermassive Black Holes at $z > 4$}",
      journal = {\apj},
         year = 2024,
        month = apr,
       volume = {964},
       number = {2},
          eid = {154},
        pages = {154},
          doi = {10.3847/1538-4357/ad3044},
archivePrefix = {arXiv},
       eprint = {2401.04159},
 primaryClass = {astro-ph.GA},
       adsurl = {https://ui.adsabs.harvard.edu/abs/2024ApJ...964..154P}
}

@misc{photutils2024,
  author       = {Larry Bradley and
                  Brigitta Sip{\H o}cz and
                  Thomas Robitaille and
                  Erik Tollerud and
                  Z\`e Vin{\'{\i}}cius and
                  Christoph Deil and
                  Kyle Barbary and
                  Tom J Wilson and
                  Ivo Busko and
                  Axel Donath and
                  Hans Moritz G{\"u}nther and
                  Mihai Cara and
                  P. L. Lim and
                  Sebastian Me{\ss}linger and
                  Simon Conseil and
                  Zach Burnett and
                  Azalee Bostroem and
                  Michael Droettboom and
                  E. M. Bray and
                  Lars Andersen Bratholm and
                  Adam Ginsburg and
                  William Jamieson and
                  Geert Barentsen and
                  Matt Craig and
                  Brett M. Morris and
                  Marshall Perrin and
                  Shivangee Rathi and
                  Sergio Pascual and
                  Iskren Y. Georgiev},
  title        = {astropy/photutils: 2.0.2},
  month        = oct,
  year         = 2024,
  publisher    = {Zenodo},
  version      = {2.0.2},
  doi          = {10.5281/zenodo.13989456},
  url          = {https://doi.org/10.5281/zenodo.13989456},
}

@misc{q3dfit2023,
 author = {{Rupke}, D.  and {Wylezalek}, D.  and {Zakamska}, N.  and {Veilleux}, S.  and {Vayner}, A.  and {Bertemes}, C.  and {Ishikawa}, Y.  and {Liu}, W.  and {Lim}, H. X. G. and {Murphree}, G.  and {Whitesell}, L.  and {McCrory}, R.  and {Anicetti}, C. },
 month = {10},
 pages = {ascl:2310.004},
 title = {q3dfit: PSF decomposition and spectral analysis for JWST-IFU spectroscopy},
 year = {2023}
}

@ARTICLE{Rauscher2024,
       author = {{Rauscher}, Bernard J.},
        title = "{NSClean: An Algorithm for Removing Correlated Noise from JWST NIRSpec Images}",
      journal = {\pasp},
         year = 2024,
        month = jan,
       volume = {136},
       number = {1},
          eid = {015001},
        pages = {015001},
          doi = {10.1088/1538-3873/ad1b36},
archivePrefix = {arXiv},
       eprint = {2306.03250},
 primaryClass = {astro-ph.IM},
       adsurl = {https://ui.adsabs.harvard.edu/abs/2024PASP..136a5001R}
}

@article{Reines2015,
 author = {{Reines}, A. E. and {Volonteri}, M. },
 doi = {10.1088/0004-637X/813/2/82},
 issn = {1538-4357},
 issue = {2},
 journal = {\apj},
 month = {10},
 pages = {82},
 title = {RELATIONS BETWEEN CENTRAL BLACK HOLE MASS AND TOTAL GALAXY STELLAR MASS IN THE LOCAL UNIVERSE},
 url = {https://iopscience.iop.org/article/10.1088/0004-637X/813/2/82},
 volume = {813},
 year = {2015}
}

@ARTICLE{RenW2025,
       author = {{Ren}, Wenke and {Silverman}, John D. and {Faisst}, Andreas L. and {Fujimoto}, Seiji and {Yan}, Lin and {Liu}, Zhaoxuan and {Tsujita}, Akiyoshi and {Aravena}, Manuel and {Davies}, Rebecca L. and {De Looze}, Ilse and {Dessauges-Zavadsky}, Miroslava and {Herrera-Camus}, Rodrigo and {Ibar}, Edo and {Jones}, Gareth C. and {Kartaltepe}, Jeyhan S. and {Koekemoer}, Anton M. and {Lin}, Yu-Heng and {Mitsuhashi}, Ikki and {Molina}, Juan and {Nanni}, Ambra and {Relano}, Monica and {Romano}, Michael and {Sanders}, David B. and {Solimano}, Manuel and {Veraldi}, Enrico and {Villanueva}, Vicente and {Wang}, Wuji and {Zamorani}, Giovanni},
        title = "{The ALPINE-CRISTAL-JWST survey: revealing less massive black holes in high-redshift galaxies}",
      journal = {\mnras},
         year = 2025,
        month = nov,
       volume = {544},
       number = {1},
        pages = {211-233},
          doi = {10.1093/mnras/staf1709},
archivePrefix = {arXiv},
       eprint = {2509.02027},
 primaryClass = {astro-ph.GA},
       adsurl = {https://ui.adsabs.harvard.edu/abs/2025MNRAS.544..211R}
}

@article{Veilleux1987,
 author = {{Veilleux}, S.  and {Osterbrock}, D. E.},
 doi = {10.1086/191166},
 issn = {0067-0049},
 journal = {\apjs},
 month = {2},
 pages = {295},
 title = {Spectral classification of emission-line galaxies},
 url = {http://adsabs.harvard.edu/doi/10.1086/191166},
 volume = {63},
 year = {1987}
}
\bibliographystyle{aasjournal}

\end{document}